\documentclass{aa}
\usepackage{graphicx}
\usepackage{pdflscape}
\usepackage{txfonts}
\usepackage[colorlinks=true,linkcolor=blue,citecolor=blue,urlcolor=blue]{hyperref}
\usepackage{etoolbox}
\apptocmd{\maketitle}{\nolinenumbers}{}{}

\date{Received XXXX / Accepted XXXX}

\begin{document}

\title{Local and Global Host-galaxy Environments of Type Ia Supernovae from Full-spectrum Fitting}
\titlerunning{Local and global SN Ia host properties}
\authorrunning{Y. Zhang et al.}

\author{Yuhui Zhang\inst{1,2,3}\thanks{\raggedright Emails: \texttt{zhangyuhui@ynao.ac.cn}; \texttt{xiangcunmeng@ynao.ac.cn}; \texttt{zhangfh@ynao.ac.cn}.}\email{zhangyuhui@ynao.ac.cn}
  \and Xiangcun Meng\inst{1,2}\footnotemark[1]\email{xiangcunmeng@ynao.ac.cn}
  \and Zhengwei Liu\inst{1,2}\email{zwliu@ynao.ac.cn}
  \and Xiejin Li\inst{1,2,3}\email{lixiejin@ynao.ac.cn}
  \and Xinghuan Wang\inst{1,2,3}\email{wangxinghuan@ynao.ac.cn}
  \and Bo Ma\inst{1,3}\email{mabo@ynao.ac.cn}
  \and Haihao~Shi\inst{1,2}\email{shihaihao@ynao.ac.cn}
  \and Xiaoyu Kang\inst{1,2}\email{kxyysl@ynao.ac.cn}
  \and Fenghui Zhang\inst{1,2}\footnotemark[1]\email{zhangfh@ynao.ac.cn}}

\institute{Yunnan Observatories, Chinese Academy of Sciences (CAS), Kunming 650216, PR China
  \and International Centre of Supernovae (ICESUN), Yunnan Key Laboratory of Supernova Research, Kunming 650216, PR China
  \and University of Chinese Academy of Sciences, Beijing 100049, PR China}

\abstract{The standardised luminosities of Type Ia supernovae (SNe Ia) remain dependent on their host galaxy properties. Host stellar mass is commonly used to correct for this dependence, but recent analyses suggest that it may not fully capture the underlying environmental effects. Stellar populations near SN explosion sites may provide a more direct measure of these effects than global host galaxy properties. Using MaNGA integral-field spectroscopy and pPXF full-spectrum fitting with BC03 templates, we compare local measurements within 1~kpc-radius apertures against global host properties for 162 SN~Ia positions in 158 hosts. Modelled colour, weighted mean stellar ages and stellar metallicities show strong correlations between local and global apertures. Despite these correlations, substantial differences remain between local and global stellar-population properties at individual SN sites. Among 57 SNe~Ia with usable light curves and paired stellar measurements, local-age fits yield larger age steps, smaller Hubble-residual scatter, and larger reductions in the mass step than global-age fits. These results indicate that local stellar age distinguishes the standardised luminosities of SNe~Ia in young and old environments more clearly than global age, and that part of this environmental dependence can be missed when only global host properties are used.}

\maketitle
\section{Introduction}\label{sec:introduction}

Type Ia supernovae (SNe Ia) are key cosmological distance indicators and provided the observational evidence for the accelerating expansion of the Universe \citep{Riess1998,Perlmutter1999}. Their peak magnitudes can be standardised using the relation between brightness and light-curve
decline rate \citep{Rust1974,Pskovskii1977,Phillips1993} and the empirical colour correction \citep{Riess1996,Tripp1998}. The Pantheon sample has a total Hubble-residual scatter of about 0.14~mag after standardisation and bias correction \citep{Scolnic2018}. The remaining dispersion may include astrophysical contributions not removed by standardisation, motivating tests of its dependence on host-galaxy properties. Modelling these dependencies remains an important source of systematic uncertainty in SN cosmology \citep{Howell2009,Vincenzi2024,Popovic2026}.

The best-established environmental dependence is the mass step: after light-curve standardisation, SNe Ia in low-mass hosts are on average fainter than those in high-mass hosts. A commonly used mass cut is $\log_{10}(M_*/M_\odot)=10$ \citep{Sullivan2010,Ginolin2025a}. Early measurements found offsets of order 0.1~mag, with amplitudes that depend on the sample and analysis \citep{Sullivan2010,Lampeitl2010}. Related luminosity correlations or steps have been reported for specific star formation rate \citep{Sullivan2010,Rigault2013,Rigault2020}, colour \citep{Roman2018,Kelsey2021,Kelsey2023}, metallicity \citep{Timmes2003,DAndrea2011,Childress2013}, and stellar population age \citep{Howell2009b,Rose2019,Son2025,Zhang2026}. Host morphology has also been related to light-curve parameters, particularly stretch \citep{Pruzhinskaya2020}. These properties are mutually correlated, and there is no consensus on a unique physical driver. Proposed explanations involve progenitor physics, dust, or their combination \citep{GraylingPopovic2025,Hayes2025,Ginolin2026,Magee2026,Sarin2026}.

Nearby galaxy surveys and integral-field spectroscopy (IFS) enable spatially resolved studies of stellar populations near SN explosion sites. SNfactory observations revealed dependencies of standardised luminosity on local H$\alpha$ emission and local specific star formation rate (LsSFR; \citealt{Rigault2013,Rigault2020}). Using LsSFR within a radius of 1~kpc as an age tracer, \citet{Rigault2020} found that SNe in statistically young environments were $0.163\pm0.029$~mag fainter than those in old environments after standardisation. However, LsSFR is an indirect tracer rather than a direct measurement of stellar age. \citet{Briday2022} further showed how the accuracy of environmental tracers can affect measured step amplitudes. Photometric studies have also identified luminosity steps associated with local $U-V$ and $g-z$ colours \citep{Roman2018,Ginolin2025a}. Recent IFS studies have also examined local stellar-population age \citep[e.g.,][]{Zhang2026}. Using HST ultraviolet imaging and MUSE spectroscopy for a sample of 169 SNe, \citet{Galbany2026} found strong relations between local environment and light-curve width, but weak relations with Hubble residuals, none exceeding $3\sigma$.

These findings raise a closely related question: how well do global host properties represent the environment at an individual SN site? \citet{Kelsey2026} compared ultraviolet-to-far-infrared spectral energy distribution (SED) fits within 3~kpc local apertures against global fits for 90 nearby SNe~Ia, showing that strong correlations between local and global host-galaxy properties do not necessarily mean that global values accurately represent local environments. Comparing local and global stellar populations within a single spectroscopic framework can therefore clarify how aperture choice affects the environmental dependencies of standardised SN~Ia luminosities.

In this work, we use Mapping Nearby Galaxies at Apache Point Observatory (MaNGA) IFS data and pPXF full-spectrum fitting \citep{Cappellari2017,Cappellari2023} with BC03 stellar-population templates \citep{BruzualCharlot2003} to derive stellar-population properties within 1~kpc-radius apertures around 162 SN~Ia positions in 158 hosts, and compare them with global host-galaxy measurements. For a subset of 57 SNe~Ia with usable light curves and paired stellar measurements, we examine light-curve correlations and fit luminosity steps using either local or global stellar age. Section~\ref{sec:data} describes the data and sample selection, and Section~\ref{sec:methods} outlines the spectral fitting, light-curve analysis, and step modelling. The results, discussion, and conclusions are presented in Sections~\ref{sec:results}, \ref{sec:discussion}, and \ref{sec:conclusions}, respectively.

\section{Data}\label{sec:data}

\subsection{MaNGA Sample}\label{subsec:manga-data}

MaNGA is the IFS survey of nearby galaxies within SDSS-IV \citep{Bundy2015}. We use the final MaNGA release in SDSS DR17 \citep{Abdurrouf2022}, specifically the Data Reduction Pipeline (DRP) dataset. The DRP data provide flux-calibrated, sky-subtracted spectra over approximately 3622--10354~\AA\ at resolving power $R\sim2000$, reconstructed on $0.5^{\prime\prime}$ per spaxel \citep{Law2016}. The reconstructed $r$-band point-spread function (PSF) has a typical full width at half maximum (FWHM) of about $2.5^{\prime\prime}$ \citep{Law2016}. The physical scale corresponding to a fixed angular FWHM increases with host distance. Therefore, a fixed physical extraction aperture does not ensure uniform spatial resolution across the sample \citep{Zhang2026}.

The SN cross-match described below identifies 233 distinct MaNGA hosts. We use DRPall host positions, spectroscopic redshifts, and the $r$-band elliptical half-light radii, axis ratios and position angles from its NASA--Sloan Atlas fields. These data supply the geometry and distance scale for the aperture extraction in Section~\ref{subsec:ppxf}. Our SN-selected hosts are subject to the MaNGA targeting and transient discovery selection effects and do not constitute a volume-limited galaxy sample.

\subsection{SN Ia Sample}\label{subsec:lightcurves}

The SN Ia parent catalogue is derived from the Transient Name Server (TNS\footnote{\url{https://www.wis-tns.org/}}), the Open Supernova Catalog (OSC; \citealt{Guillochon2017}), and additional Pantheon+--MaNGA associations \citep{Scolnic2022}. The TNS branch selects objects classified as SN Ia and searches for MaNGA hosts within $40\arcsec$. Candidate hosts must satisfy $|z_{\rm SN}-z_{\rm host}|\leq0.003$ whenever a SN redshift is available. We rank candidates by directional-light-radius distance \citep[DLR,][]{Gupta2016}
using the MaNGA half-light ellipse. We place the origin at the centre of the host galaxy and use its projected major and minor axes as the coordinate axes. The SN position in this system is $(x_{\rm maj},y_{\rm min})$, in arcseconds. Let $a$ be the DRPall $r$-band half-light semimajor-axis length in arcseconds and $b$ the minor-to-major axis ratio. The corresponding semiminor-axis length is $ab$, also in arcseconds. We define the dimensionless DLR distance as
\begin{equation}
d_{\rm DLR}=\sqrt{\left(\frac{x_{\rm maj}}{a}\right)^2+
                     \left(\frac{y_{\rm min}}{ab}\right)^2}.
\label{eq:ddlr}
\end{equation} 
We retain the candidate with the smallest $d_{\rm DLR}$ when $d_{\rm DLR}\leq4$. The OSC objects were matched following \citet{Zhang2021}.

The TNS and OSC match lists contain 175 and 67 SNe Ia, respectively. We reconcile the catalogues using the following operational matching rules
adopted for this analysis. Within a common MaNGA plate--IFU, we accept the nearest
unmatched TNS entry within $5\arcsec$; otherwise, a match across all hosts is accepted only within $1\arcsec$. Each accepted counterpart is removed from subsequent matching to enforce a one-to-one association. This identifies 27 duplicate entries and leaves 215 distinct SN positions. The Pantheon+--MaNGA cross-match yields 46 SN--host associations. We identify 19 duplicates already included in the TNS--OSC sample through SN aliases or positional matches within the same host. The remaining 27 SN positions are added to the catalogue. The resulting parent catalogue contains 242 SN positions in 233 hosts, spanning host redshifts $0.0037\lesssim z\lesssim0.1335$. We obtain 181 usable local--global pairs in 177 hosts after requiring at least 80\% local
usable-area coverage and valid fits in both apertures. After excluding 18 outliers as described in Section~\ref{subsec:comparison-method}, the sample consists of 163 SNe in 159 hosts.

We check the uncertainties in the host's global light-weighted (LW) and mass-weighted (MW) stellar metallicities. We exclude any SN position whose global LW or MW stellar-metallicity uncertainty exceeds 0.5~dex. This removes SN~2007lt (MaNGA 12066-1902), whose LW and MW uncertainties are 0.605 and 0.595~dex, respectively. We use the remaining 162 positions in 158 hosts for all stellar property comparisons (Table~\ref{tab:sample-selection}).

For the light-curve analysis, we extract ZTF $gri$ difference-imaging photometry from the ZTF Forced Photometry Service (ZFPS; \citealt{Masci2023}) for 163 candidate SNe in our parent catalogue observed during the ZTF survey, extending the analysis of \citet{Zhang2026}. The photometry is corrected for the baseline flux \citep{Zhang2026} and Milky Way extinction (Section~\ref{subsec:lc-fitting}). Following \citet{Rigault2025}, we use detections with flux signal-to-noise ratio $\geq5$ within the rest-frame window $[-10,+40]$~d, combining multiple detections in the same filter on the same integer MJD day into a single observation whose mean phase determines whether it falls before or after maximum light. We require at least seven such observations across at least two filters, including at least two before and two after maximum light. For the SALT2 fits, we adopt the stretch and colour cuts $|x_1|<3$ and $-0.2<c<0.8$ \citep{Ginolin2025b}, and further require a converged fit with a stable phase window, a valid covariance, $\sigma_{t_0}<1$~d, $\sigma_{x_1}<1$, $\sigma_c<0.1$, and a fit probability larger than $10^{-7}$.

In total, 83 SNe in 81 hosts pass these light-curve quality cuts, of which 78 in 76 hosts have valid global stellar measurements. The $3\sigma$ baseline Hubble-residual clipping described in Section~\ref{subsec:steps} removes four SNe, leaving 74 in 72 hosts; 16 of these lack acceptable paired local stellar measurements, leaving 58 SNe in 56 hosts. After inspecting the light curves and the age--stretch relation, we further exclude SN~2025ahie: although its fit formally passes the quality cuts, it relies on only seven observations, has a gap from $-6.3$ to $+11.8$~d around maximum light, and yields an extreme stretch ($x_1=-2.95\pm0.63$). The remaining 57 SNe in 55 hosts form the common sample for the light-curve correlation and luminosity-step analyses (Table~\ref{tab:sample-selection}).

\begin{table}[!htbp]
\caption{Sample selection\label{tab:sample-selection}}
\centering
\small
\begin{tabular}{lrr}
\hline\hline
Selection & SN positions & Hosts \\
\hline
\multicolumn{3}{c}{Stellar property comparisons} \\
Cross-matched catalogue & 242 & 233 \\
Valid local--global pairs & 181 & 177 \\
After excluding age outliers & 163 & 159 \\
After common quality screen & 162 & 158 \\
\hline
\multicolumn{3}{c}{ZFPS light-curve analysis} \\
ZFPS candidate light curves & 163 & --- \\
Pass light-curve quality cuts & 83 & 81 \\
Valid global stellar measurements & 78 & 76 \\
After baseline residual clipping & 74 & 72 \\
Complete paired measurements & 58 & 56 \\
After excluding SN~2025ahie & 57 & 55 \\
\hline\hline
\end{tabular}
\end{table}

\section{Methods}\label{sec:methods}

\subsection{Local and Global Stellar-population Measurements}
\label{subsec:ppxf}

\emph{Aperture extraction}. We extract a circular spectrum within 1~kpc of each SN position, following the aperture scale used by \citet{Rigault2020,Zhang2026}. For the global spectrum, we sum over the usable footprint of the host's MaNGA IFU. We weight each spaxel by the fraction of its area inside the aperture that is usable. For a local aperture, the ratio of the weighted spaxel area to the nominal circular area must be at least 80\%. For each spectrum, we
retain wavelengths with valid measurements over at least 98\% of this usable area. We correct each spectrum for Milky Way extinction using the MaNGA DRP \texttt{EBVGAL} $E(B-V)$ value \citep{Law2016} and the \citet{Fitzpatrick1999} (F99) extinction curve with $R_V=3.1$. Following previous SN~Ia environment studies, we adopt a flat $\Lambda$CDM cosmology with $H_0=70$~km~s$^{-1}$~Mpc$^{-1}$ and $\Omega_m=0.3$ for physical aperture sizes and theoretical distance moduli.

\emph{Spectral fitting}. We fit the rest-frame air-wavelength interval 3540.5--8750~\AA\ with pPXF
\citep{Cappellari2017,Cappellari2023}. We use the 2016 update of the BC03 simple stellar population (SSP) templates \citep{BruzualCharlot2003,BC03Release2016}, with the MILES \citep{SanchezBlazquez2006} and STELIB \citep{LeBorgne2003} spectral segments and a Chabrier IMF \citep{Chabrier2003}. The SSP templates cover seven metallicities ($Z=0.0001$--0.1), with ages ranging from 1~Myr to the age of the Universe at each host redshift. We use a tenth-degree multiplicative polynomial to account for continuum-shape differences without explicitly fitting stellar attenuation. We apply second-order regularisation on the log-age and metallicity grid. After rescaling the noise so the unregularised fit has unit reduced $\chi^2$, we increase the penalty until the data $\chi^2$ rises by $\sqrt{2N_{\rm good}}$, where $N_{\rm good}$ is the number of retained spectral pixels \citep{Cappellari2017,Cappellari2023}. The pPXF regularisation parameter is capped at $10^6$.

\emph{Uncertainty estimation}. We include the spatial covariance provided by MaNGA when calculating the uncertainty of each aperture spectrum. We also include the wavelength covariance introduced when matching the spectral resolution. We estimate the statistical errors from ten wild-bootstrap refits \citep{Wu1986}, keeping the regularisation strength fixed. These errors depend on the adopted templates, covariance approximation and regularisation. They do not include the unmeasured full wavelength-to-wavelength covariance, the cross-aperture covariance between local and global measurements, or systematic uncertainties from the SSP models.

\emph{Derived stellar population properties}. We derive aperture-integrated stellar mass $M_*$, SSP-modelled colour $(u-r)_{\rm SSP}$, and LW and MW ages and metallicities. Stellar mass includes living stars and remnants. Let $f_{q,j}$ be the normalised light or mass fraction of SSP template $j$, so that
$\sum_j f_{q,j}=1$. We compute \begin{equation} \begin{aligned} \mathrm{Age}_q&=\sum_j
f_{q,j}\log_{10}(t_j/\mathrm{yr}),\\ [\mathrm{M/H}]_q&=\sum_j f_{q,j}[\mathrm{M/H}]_j,
\quad q\in\{\mathrm{LW},\mathrm{MW}\}. \end{aligned} \end{equation}
The light fractions refer to template normalisation over 5070--5950~\AA. The mass fractions follow from the current living-star-plus-remnant masses in the BC03 templates \citep{BruzualCharlot2003,BC03Release2016}. Here, $[\mathrm{M/H}]_j=\log_{10}[(Z_j/X_j)/(0.02/0.70)]$ is the total metallicity of template $j$, with metal and hydrogen mass fractions $Z_j$ and $X_j$ taken from the BC03 template metadata.

We define the SSP-modelled colour as
\begin{equation}
 (u-r)_{\rm SSP}=-2.5\log_{10}\left(\frac{\langle f_\nu\rangle_u}{\langle f_\nu\rangle_r}\right).
\end{equation}

The SSP-modelled colour is expressed in the AB system \citep{OkeGunn1983} using the adopted rest-frame SDSS $u$ and $r$ response curves \citep{Doi2010}. It is synthesised from the fitted stellar-template mixture,
excluding gas emission and the multiplicative polynomial. The resulting colour is therefore model-dependent and does not represent direct aperture photometry.

\subsection{Local--global Comparisons}\label{subsec:comparison-method}

Following the paired local--global approach of \citet{Kelsey2026}, we compare properties measured at each SN location with the corresponding host value. We estimate a robust centre and covariance in the two-dimensional space of local and global
LW mean log age using the minimum covariance determinant (MCD) estimator \citep{Rousseeuw1999}. We exclude 18 positions whose squared robust Mahalanobis distances exceed the 0.9973 quantile of a $\chi^2$ distribution with two degrees of freedom. The final stellar property sample contains 162 objects in 158 hosts. The 57-SN light-curve sample follows the separate selection described in Section~\ref{subsec:lightcurves}.

For each property, we define the local--global difference as $\Delta X=X_{\rm local}-X_{\rm global}$ and summarise its distribution using the median and normalised median absolute deviation (NMAD). We treat each SN position as one data point, so two SNe in the same host share the same global measurement.

We use the Bayesian linear regression of \citet{Kelly2007}, implemented in \texttt{LinMix}, for the stellar local--global, radial, light-curve and gas-phase abundance relations. The model relates the latent values by $y=\alpha+\beta x+\epsilon$, with a constant Gaussian intrinsic scatter in $y$ and a three-component Gaussian mixture for the distribution of $x$. The likelihood uses the reported Gaussian statistical errors on both axes where available. We treat $d_{\rm DLR}$ as fixed in the radial fits and propagate the reported errors on the vertical axis. We set the cross-axis measurement covariance to zero for the stellar local--global and light-curve relations and include the available cross-aperture covariance for gas-phase abundances. The regression likelihood treats SN positions as independent. We use four Markov chains to estimate posterior medians and central 95\% credible intervals. Shaded bands show pointwise 95\% credible intervals for the fitted mean relation.

We split the 162 SN positions at the median $d_{\rm DLR}$ of 0.659. The near and far groups each contain 81 positions. For each stellar property, we fit local values against global values with LinMix in the full sample and in each group. We also calculate Pearson $r$ and Spearman $\rho$ for all three samples.
\subsection{Light-curve Fitting}\label{subsec:lc-fitting}

We fit the ZFPS light curves with SALT2 \citep{Guy2007}, using the SALT2-T21 \citep{Taylor2021} version in sncosmo. We account for Milky Way dust using the SFD $E(B-V)$ at each SN position \citep{Schlegel1998}, the F99 law \citep{Fitzpatrick1999}, and $R_V=3.1$. At fixed heliocentric redshift, we fit the time of maximum $t_0$, amplitude $x_0$, stretch $x_1$, and colour $c$. A preliminary fit initialises the final fit over the rest-frame phase window $[-10,+40]$~d \citep{Rigault2025}.

For cosmological distances, MaNGA host redshifts are transformed to the CMB frame and corrected using the 2M++ velocity field \citep{Carrick2015}. We adopt an additional velocity uncertainty $\sigma_{\rm pec}=250$~km~s$^{-1}$ in the corrected-redshift analysis as adopted in \citet{Riess2016, Brout2019}. The same flat $\Lambda$CDM cosmology is used for theoretical distance moduli.

\subsection{Luminosity-step Analysis}\label{subsec:steps}

We fit an age step together with the standardisation parameters $\alpha$, $\beta$, $M$ and $\sigma_{\rm int}$, using either local or global LW or MW mean log age. We also fit a mass-only model and joint age--mass models. Every mass step uses the global stellar mass measured over the usable MaNGA IFU footprint. Writing $A_i=\mathrm{Age}_i$ and $m_i=\log_{10}(M_{*,\mathrm{global},i}/M_\odot)$, we define the binary step indicators
\begin{equation}
S_{A,i}=
\begin{cases}
1, & A_i\leq A_{\rm thr},\\
0, & A_i>A_{\rm thr},
\end{cases}
\qquad
S_{M,i}=
\begin{cases}
1, & m_i\leq M_{\rm thr},\\
0, & m_i>M_{\rm thr}.
\end{cases}
\end{equation}
Thus, $S_{A,i}=1$ identifies the young group and $S_{M,i}=1$ identifies the low-mass group. We then use
\begin{equation}
 \begin{split}
r_i={}&m_{B,i}+\alpha x_{1,i}-\beta c_i-M\\
     &-\mu_{\rm th}(z_i)-\Delta_A S_{A,i}-\Delta_M S_{M,i}.
\end{split}
\end{equation}
Here, the age step $\Delta_A$ is the fitted mean Hubble residual for SNe in young environments minus that in old environments. A positive step value means that SNe in young environments are fainter after light-curve standardisation than those in old environments. The mass step $\Delta_M$ is the fitted mean Hubble residual for SNe in low-mass hosts minus that in high-mass hosts. In the joint model, $M$ is the standardised absolute-magnitude intercept for the old, high-mass reference group. The baseline model includes neither environmental step. The age-only and mass-only models include only their respective step terms. We minimise
\begin{equation}
 -2\ln\mathcal{L}=\sum_i\left[\ln(2\pi V_i)+r_i^2/V_i\right],
\end{equation}
where the total residual variance combines the SALT2 measurement variance, the peculiar-velocity contribution, and the intrinsic variance:
\begin{equation}
V_i=\sigma_{{\rm SALT},i}^2+\sigma_{\mu,{\rm pec},i}^2+\sigma_{\rm int}^2.
\label{eq:step-variance}
\end{equation}

We obtain $\sigma_{{\rm SALT},i}^2$ by propagating the fitted
covariance of $(x_0,x_1,c)$ through $m_B+\alpha x_1-\beta c$.
For this propagation we approximate $m_B$ as a function of $x_0$
alone, with derivative $-2.5/(x_0\ln 10)$. We recompute this
variance as $\alpha$ and $\beta$ vary.

At low redshift, $\mu\simeq5\log_{10}z+\mathrm{constant}$.
The peculiar-velocity contribution is therefore
$\sigma_{\mu,{\rm pec},i}=(5/\ln 10)\,\sigma_z/z_{{\rm cor},i}$,
with $\sigma_z=\sigma_{\rm pec}/c_{\rm light}$ and $c_{\rm light}$
the speed of light. We use the velocity uncertainty specified in
Section~\ref{subsec:lc-fitting}.

We first fit the Tripp model \citep{Tripp1998} without an environmental step to the 78 SNe with valid global stellar measurements that pass the light-curve cuts. We reject objects with $|r_i|/\sqrt{V_i}>3$ and refit the baseline to the remaining objects. We repeat this procedure until all remaining objects pass the cut. No further clipping is applied in the subsequent fits. All subsequent fits---the no-step baseline, single-step, and joint models---use the same 57-SN sample defined in Section~\ref{subsec:lightcurves}.
We test the midpoint between each pair of consecutive mass or age measurements and require at least 15 SNe in each group. For each property, we choose the threshold that gives the highest likelihood in its single-step fit. We then use the same threshold in the corresponding single-step fits and joint fits. Local and global ages have different thresholds, which are listed in Table~\ref{tab:age-steps}. 

Only five of the 57 SNe have $\log_{10}(M_*/M_\odot)<10$, so the conventional mass cut of 10 would leave too few SNe in the low-mass group. Instead, our likelihood-selected threshold of 10.787 splits this predominantly massive sample at a higher mass than the conventional cut of 10, as discussed in \citet{Zhang2026}. We apply this same mass threshold in both the mass-only and joint fits for a direct comparison, without interpreting it as the conventional mass step at $\log_{10}(M_*/M_\odot)=10$.

The reported step errors are calculated after the selected thresholds have been fixed, so they do not include the uncertainty in choosing the thresholds. The ratio $\Delta_A/\sigma_{\Delta_A}$ gives the significance of an age step for a fixed threshold, but it does not test whether the local and global step amplitudes are different. To compare the Hubble residual scatter in our sample, we calculate the weighted root-mean-square (wRMS) defined by \citet{Ivezic2014}, 
\begin{equation} {\rm wRMS}=\sqrt{\frac{\sum_i
w_{0,i}r_i^2}{\sum_i w_{0,i}}}, \qquad w_{0,i}=1/V_{0,i}, \end{equation} 
where $V_{0,i}$ comes from the common 57-SN no-step fit. We fix these weights across all models.

\section{Results}\label{sec:results}

We examine local and global measurements of six stellar properties: stellar mass, SSP-modelled $(u-r)$ colour, LW and MW mean log ages, and LW and MW metallicities. Host mass is widely used in SN luminosity corrections \citep{Kelly2010,Sullivan2010,Lampeitl2010}. Environmental dependencies have also been reported for colour \citep{Roman2018,Kelsey2021,Kelsey2023,Ginolin2025a}, metallicity \citep{DAndrea2011,Childress2013} and stellar-population age \citep{Rose2019,Rigault2020,Wiseman2023,Zhang2026}. 

We first compare local and global stellar properties in Section~\ref{subsec:localglobal-results} and examine how the local--global differences depend on SN position in Section~\ref{subsec:near-far-results}. We then test how the six stellar properties relate to the light-curve parameters in Section~\ref{subsec:lightcurve-results}, and examine how local and global ages affect the age and mass steps in Section~\ref{subsec:step-results}. Finally, we compare local and global gas-phase oxygen abundances in Section~\ref{subsec:gas-metallicity} and test whether the local--global stellar property relations change with host redshift in Section~\ref{subsec:redshift-robustness}.

\subsection{Local--global stellar property relations}\label{subsec:localglobal-results}

\subsubsection{Correlations and Offsets}\label{subsubsec:localglobal-correlations}

\begin{figure*}[!tp]
\centering
\includegraphics[width=\textwidth]{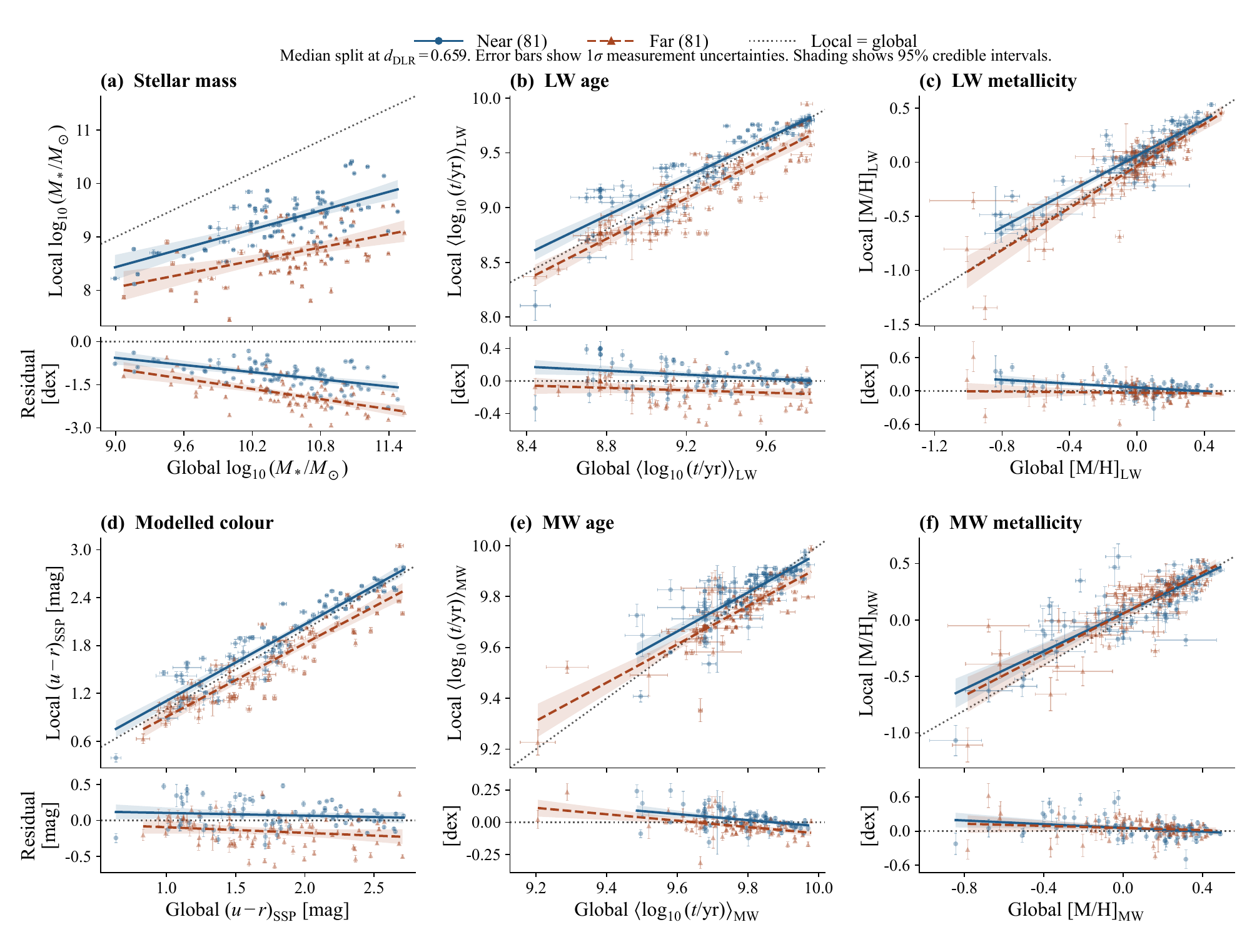}
\caption{Local and global stellar properties for 162 SN positions in 158 hosts. Blue circles show the near group, and orange triangles show the far group. The blue solid and orange dashed lines show the LinMix fits. The shaded bands show pointwise 95\% credible intervals for the fitted means. The bottom panels show residuals, defined as $X_{\rm local}-X_{\rm global}$. Dotted lines mark equality in the top panels and zero in the bottom panels. Error bars show $1\sigma$ statistical uncertainties from ten bootstrap refits. In the bottom panels, we add the local and global errors in quadrature.}
\label{fig:stellar-properties}
\end{figure*}

\begin{table*}[!tp]
\centering
\small
\setlength{\tabcolsep}{5.5pt}
\renewcommand{\arraystretch}{1.15}
\caption{Local--global relations for stellar properties\label{tab:stellar-properties}}
\begin{tabular*}{\textwidth}{@{\extracolsep{\fill}}lrrrrrr@{}}
\hline\hline
Statistic & $\log_{10}(M_*/M_\odot)$ & $(u-r)_{\rm SSP}$ & $\mathrm{Age}_{\rm LW}$ & $\mathrm{Age}_{\rm MW}$ & $[\mathrm{M/H}]_{\rm LW}$ & $[\mathrm{M/H}]_{\rm MW}$ \\
\hline
\multicolumn{7}{c}{Full sample ($N=162$)} \\
\hline
LinMix $\beta$ & $0.474$ & $0.963$ & $0.933$ & $0.792$ & $0.874$ & $0.862$ \\
Pearson $r$ & 0.449 & 0.906 & 0.881 & 0.788 & 0.870 & 0.804 \\
Spearman $\rho$ & 0.386 & 0.901 & 0.888 & 0.776 & 0.818 & 0.728 \\
\hline
\multicolumn{7}{c}{Near ($N=81$)} \\
\hline
LinMix $\beta$ & $0.586$ & $0.962$ & $0.878$ & $0.766$ & $0.827$ & $0.837$ \\
Pearson $r$ & 0.662 & 0.940 & 0.904 & 0.772 & 0.904 & 0.797 \\
Spearman $\rho$ & 0.548 & 0.939 & 0.923 & 0.828 & 0.863 & 0.712 \\
\hline
\multicolumn{7}{c}{Far ($N=81$)} \\
\hline
LinMix $\beta$ & $0.415$ & $0.922$ & $0.926$ & $0.753$ & $0.972$ & $0.907$ \\
Pearson $r$ & 0.468 & 0.909 & 0.897 & 0.818 & 0.859 & 0.814 \\
Spearman $\rho$ & 0.418 & 0.902 & 0.906 & 0.804 & 0.790 & 0.747 \\
\hline
\multicolumn{7}{c}{Full-sample local--global differences} \\
\hline
Median $\Delta X$ & $-1.476$ & $-0.019$ & $-0.016$ & $-0.005$ & $+0.018$ & $+0.048$ \\
NMAD & 0.640 & 0.200 & 0.142 & 0.060 & 0.113 & 0.143 \\
\hline
\multicolumn{7}{c}{Near--far comparison at the median global value} \\
\hline
Global median & $10.542$ & $1.768$ & $9.310$ & $9.782$ & $0.047$ & $0.183$ \\
Fitted far $-$ near & $-0.645$ & $-0.230$ & $-0.187$ & $-0.053$ & $-0.088$ & $+0.010$ \\
\hline\hline
\end{tabular*}
\par\smallskip
{\raggedright\footnotesize\textit{Notes.} LinMix fits use global values on the horizontal axis and local values on the vertical axis; $\beta$ is the posterior median slope. $N$ counts SN positions. The near and far groups are split at $d_{\rm DLR}=0.659$. Here, $\Delta X=X_{\rm local}-X_{\rm global}$, and NMAD describes the variation in these differences. For each property, the last two rows evaluate the near and far fitted relations at the same global value, which is given in the ``Global median'' row. ``Fitted far $-$ near'' is the fitted local value for the far group minus that for the near group at this global value. The medians, NMADs and fitted differences are in dex, except for colour, which is in mag.\par}
\end{table*}

We first compare the local and global measurements directly. As shown in Figure~\ref{fig:stellar-properties}, local stellar masses are generally lower than global stellar masses because the local aperture covers a smaller area than the global IFU footprint. Colour, age and stellar metallicity show clear local--global correlations, with high global values generally corresponding to high local values. However, SN sites with similar global values can still have different local values. Table~\ref{tab:stellar-properties} gives the slopes and correlations.

The bottom panels show the differences between local and global measurements, calculated as $X_{\rm local}-X_{\rm global}$. For the full sample, the median colour and age differences are close to zero, but the differences vary substantially from one SN site to another. After splitting the sample at the median normalised distance ($d_{\rm DLR}=0.659$) into inner (near) and outer (far) groups, the fitted local properties of the near group differ from those of the far group at fixed global values. At the median global values, SN sites in the far group have lower local stellar masses, bluer local colours (by $0.23$~mag at the median global colour of $1.77$~mag), and younger local LW and MW ages than those in the near group (Table~\ref{tab:stellar-properties}). These differences reflect the lower stellar surface density and higher fraction of young stars at outer radii than at inner radii, which we examine further as a function of $d_{\rm DLR}$ in Section~\ref{subsec:near-far-results}. The near--far separation is less clear for stellar metallicity than for colour and age, especially for MW metallicity. We note that the mean stellar metallicities depend strongly on the adopted SSP templates. Different templates can give substantially different mean metallicities for the same spectrum \citep{Ge2019,Cappellari2023}. The metallicity values reported here are obtained with BC03 templates and should therefore be interpreted with caution.

The smaller scatter in local--global MW age differences compared with LW age may reflect the different weighting schemes. Young populations produce more optical light per unit mass than old populations, so even a small young component strongly affects LW age, whereas MW age gives greater weight to old stars and is less sensitive to young components than LW age. This also explains why MW ages are generally older than LW ages.

The global spectrum combines light from regions with different stellar populations. A change confined to the SN site therefore has only a limited effect on the measured global colour or age, and similar global values can correspond to different local environments. The strong correlations show that global colour and age follow broad stellar-population trends across the sample, but they do not mean that global measurements can replace local measurements at individual SN sites. In Section~\ref{subsubsec:normalized-discrepancy}, we compare the local--global differences with their measurement uncertainties. In Section~\ref{subsec:near-far-results}, we test how these differences change with distance from the host centre.

\subsubsection{Differences Relative to Measurement Uncertainties}\label{subsubsec:normalized-discrepancy}

Following the discrepancy test of \citet[equation~3 and figure~5]{Kelsey2026}, we examine whether the local--global differences can be explained by the statistical uncertainties. For each SN position and property, we define
\begin{equation}
\sigma_{\rm diff}=\sqrt{\sigma_{\rm global}^2+\sigma_{\rm local}^2},
\qquad
D_X=\frac{|X_{\rm global}-X_{\rm local}|}{\sigma_{\rm diff}}.
\label{eq:normalized-discrepancy}
\end{equation}
Here, $\sigma_{\rm diff}$ is the combined statistical uncertainty. $D_X$ measures the size of the local--global difference in units of this uncertainty.

\begin{figure*}[!tp]
\centering
\includegraphics[width=\textwidth]{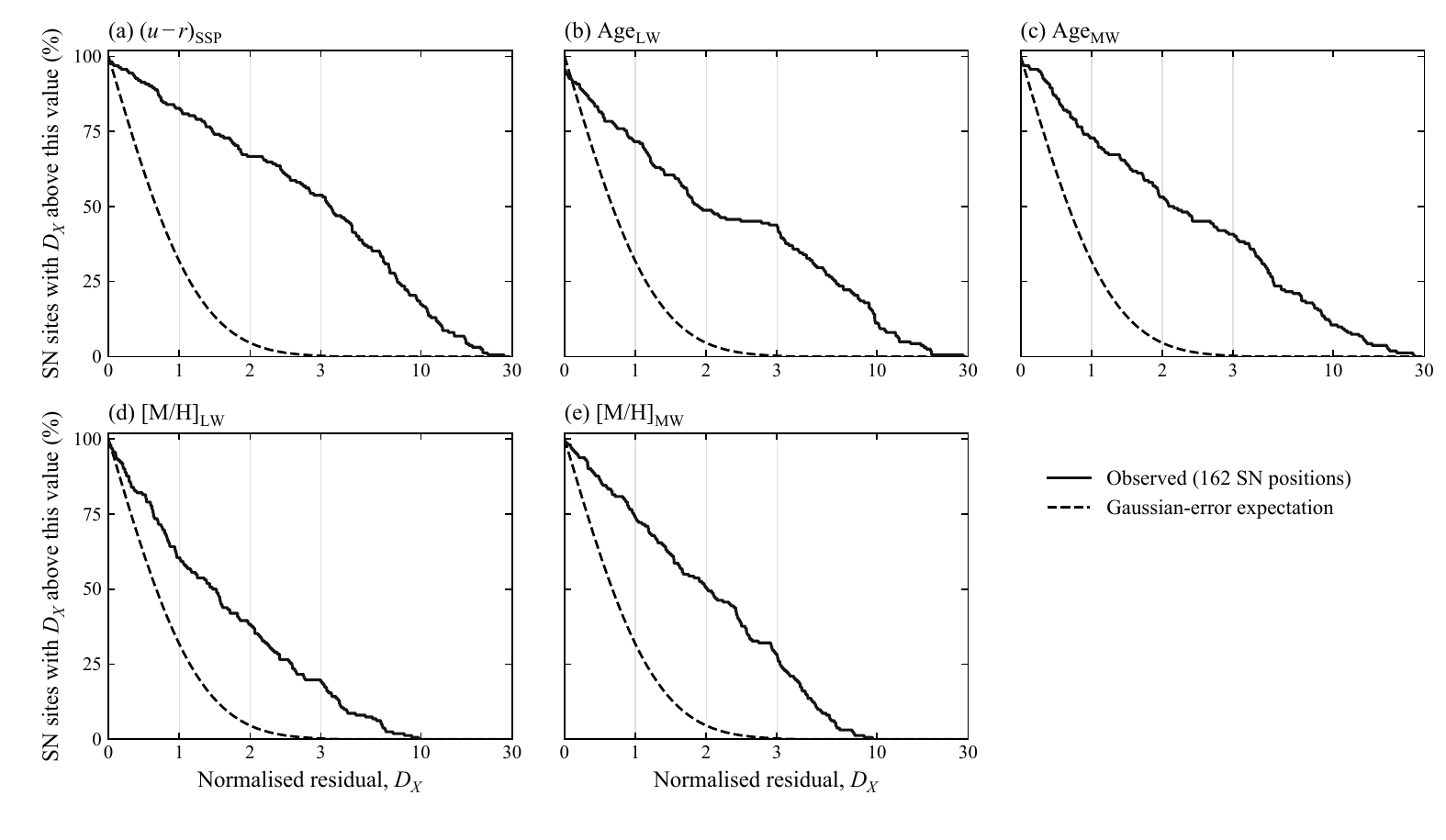}
\caption{At each value of the normalised residual $D_X$, the curves show the percentage of SN positions with a larger $D_X$. For example, the value at $D_X=1$ is the percentage whose absolute local--global difference exceeds its combined $1\sigma$ statistical uncertainty. Black solid curves show the observations and dashed curves show the expectation for equal underlying values with independent Gaussian measurement errors. Curves above the reference indicate an excess of large residuals. The horizontal scale is linear up to $D_X =3$ and logarithmic above it. The normalisation uses conditional statistical errors and omits cross-aperture covariance and SSP-model systematics.}
\label{fig:normalized-discrepancy}
\end{figure*}

$D_X$ follows a standard half-normal distribution if the true local and global values are equal and their statistical errors are independent Gaussians. The dashed curve in Figure~\ref{fig:normalized-discrepancy} shows the corresponding expected fraction exceeding each threshold---for example, $31.7\%$ above $D_X=1$---providing a common reference for all five properties.

We apply this test to colour, LW and MW ages, and LW and MW stellar metallicities. Stellar mass is excluded because the local and global apertures cover different areas, so equal underlying masses are not expected.

For all five properties, the observed curves lie above the reference, showing that large local--global differences occur more often than predicted by the adopted statistical errors. The KS tests also reject the reference distribution. This excess remains when only one SN position is retained from each host, so it is not caused by repeated hosts. The observed distributions therefore differ from the reference under our adopted error model.

\subsection{Dependence on SN Position within the Host}\label{subsec:near-far-results}

Previous studies have shown that galaxy stellar-population properties typically vary with distance from the host centre \citep[e.g.,][]{Bell2000,GonzalezDelgado2015,Goddard2017,Kang2023}, and that SN~Ia properties and subpopulations also depend on radial position within their hosts \citep{Wang1997,Wang2013,Meng2023}. In Section~\ref{subsubsec:localglobal-correlations}, we found that at the same global colour or age, the far group has bluer local colours and younger local ages than the near group. These differences suggest that local--global offsets may vary with SN position. We therefore use the distance of each SN from its host centre to test for a radial trend.

\begin{figure*}[!tp]
\centering
\includegraphics[width=\textwidth]{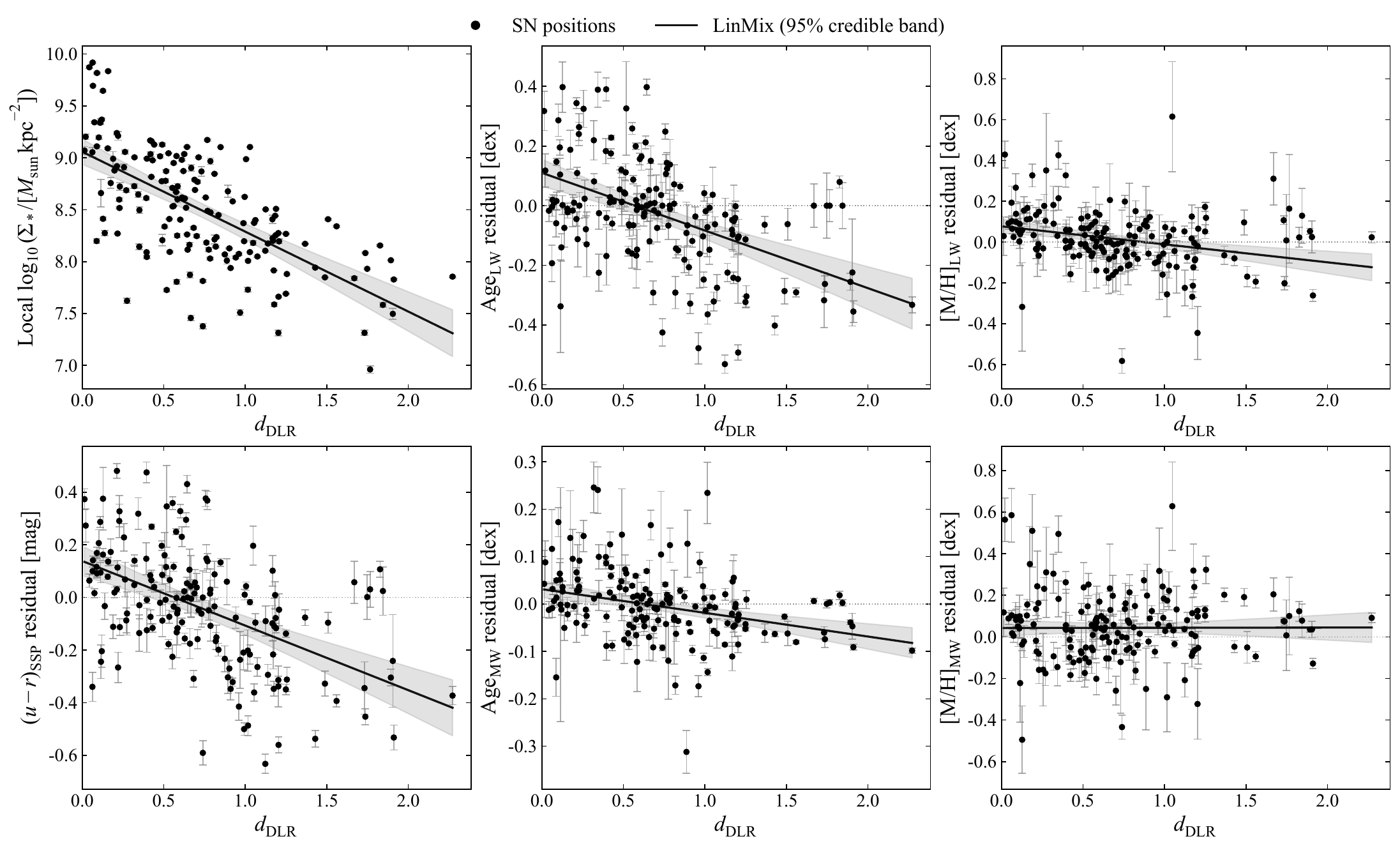}
\caption{Stellar properties versus normalised host-centric distance $d_{\rm DLR}$ for 162 positions. Panel (a) shows local log stellar-mass surface density, while panels (b)--(f) show residuals in LW age, LW metallicity, SSP-modelled colour, MW age and MW metallicity. Each residual is defined as local minus global. Black circles mark SN positions. Black lines and grey bands show LinMix posterior medians and pointwise 95\% credible intervals for the fitted means. Error bars show the statistical uncertainties estimated from ten bootstrap refits. For stellar mass, they show the uncertainty in local surface density. For the other properties, the local and global uncertainties are added in quadrature.}
\label{fig:offset-vs-ddlr}
\end{figure*}

Figure~\ref{fig:offset-vs-ddlr} shows the local--global offsets $\Delta X=X_{\rm local}-X_{\rm global}$ against $d_{\rm DLR}$ for colour, age and metallicity. For stellar mass, we use the local stellar-mass surface density.

Both the colour and age offsets decrease with distance from the host centre: inner SN sites tend to be locally redder and older than the global host average, whereas outer SN sites tend to be locally bluer and younger. This radial segregation is a natural consequence of inside-out galaxy growth \citep[e.g.,][]{Bell2000,Perez2013,GonzalezDelgado2015,Goddard2017,Kang2023}, in which central regions form most of their stars early and today host older, redder, and denser stellar populations than the outer discs, where star formation persists longer than in the central regions. An integrated global spectrum smooths over these radial gradients and can differ systematically from the local stellar population at the SN site, because it blends light across all radii.

The local stellar-mass surface density also decreases with $d_{\rm DLR}$. Unlike global stellar mass, which is a single integrated value for the entire host and cannot reflect radial variations within a galaxy, local stellar-mass surface density captures how stellar density changes with distance from the host centre.

The LW metallicity offset decreases with distance, whereas the MW metallicity offset shows no clear change. The evidence for a radial metallicity trend therefore depends on whether luminosity or mass weighting is used. The interpretation of both metallicity results also depends on the adopted SSP templates, as discussed in Section~\ref{subsubsec:localglobal-correlations}.

Table~\ref{tab:near-far-residual-ks} confirms these radial trends using KS tests between the near and far groups: outer SN sites have lower local stellar-mass surface densities than inner sites and are locally bluer and younger relative to their host averages, whereas stellar metallicity shows a significant radial offset only under luminosity weighting. Together with Section~\ref{subsubsec:localglobal-correlations}, these results show that global measurements alone cannot capture the radial variations in local SN~Ia environments. In Section~\ref{subsec:lightcurve-results}, we examine how both local and global stellar properties relate to the SALT2 light-curve parameters $x_1$ and $c$.

\begin{table}[!htbp]
\centering
\small
\caption{Near--far comparisons of local mass surface density and stellar property differences.\label{tab:near-far-residual-ks}}
\begin{tabular}{lrrr}
\hline\hline
Property & Near median & Far median & $p_{\rm KS}$ \\
\hline
$\log_{10}\Sigma_{*,\mathrm{local}}$ & $+8.816$ & $+8.180$ & $7.6\times10^{-12}$ \\
$(u-r)_{\rm SSP}$ & $+0.066$ & $-0.117$ & $8.9\times10^{-7}$ \\
$\mathrm{Age}_{\rm LW}$ & $+0.014$ & $-0.074$ & $8.9\times10^{-7}$ \\
$\mathrm{Age}_{\rm MW}$ & $+0.017$ & $-0.028$ & $2.2\times10^{-4}$ \\
$[\mathrm{M/H}]_{\rm LW}$ & $+0.049$ & $-0.013$ & $4.3\times10^{-4}$ \\
$[\mathrm{M/H}]_{\rm MW}$ & $+0.041$ & $+0.058$ & $0.828$ \\
\hline\hline
\end{tabular}
\par\smallskip
{\raggedright\footnotesize\textit{Notes.} For mass, the medians refer to local $\log_{10}[\Sigma_*/(M_\odot\,\mathrm{kpc}^{-2})]$. For the other properties, they refer to local-minus-global differences, in dex except for colour, which is in mag. The median $d_{\rm DLR}$ split gives 81 near and 81 far positions. The listed probabilities are nominal two-sided two-sample KS probabilities for the near and far distributions. The calculation uses positions as the sampling units.\par}
\end{table}

\subsection{Light-curve Parameters}\label{subsec:lightcurve-results}
We examine how all six stellar properties relate to the SALT2 light-curve width parameter $x_1$ and colour parameter $c$, comparing local and global measurements for the same objects. We use the common sample of 57 SNe~Ia in 55 hosts from Section~\ref{subsec:lightcurves}.

\begin{figure*}[!tp]
\centering
\includegraphics[width=\textwidth,height=0.84\textheight,keepaspectratio]{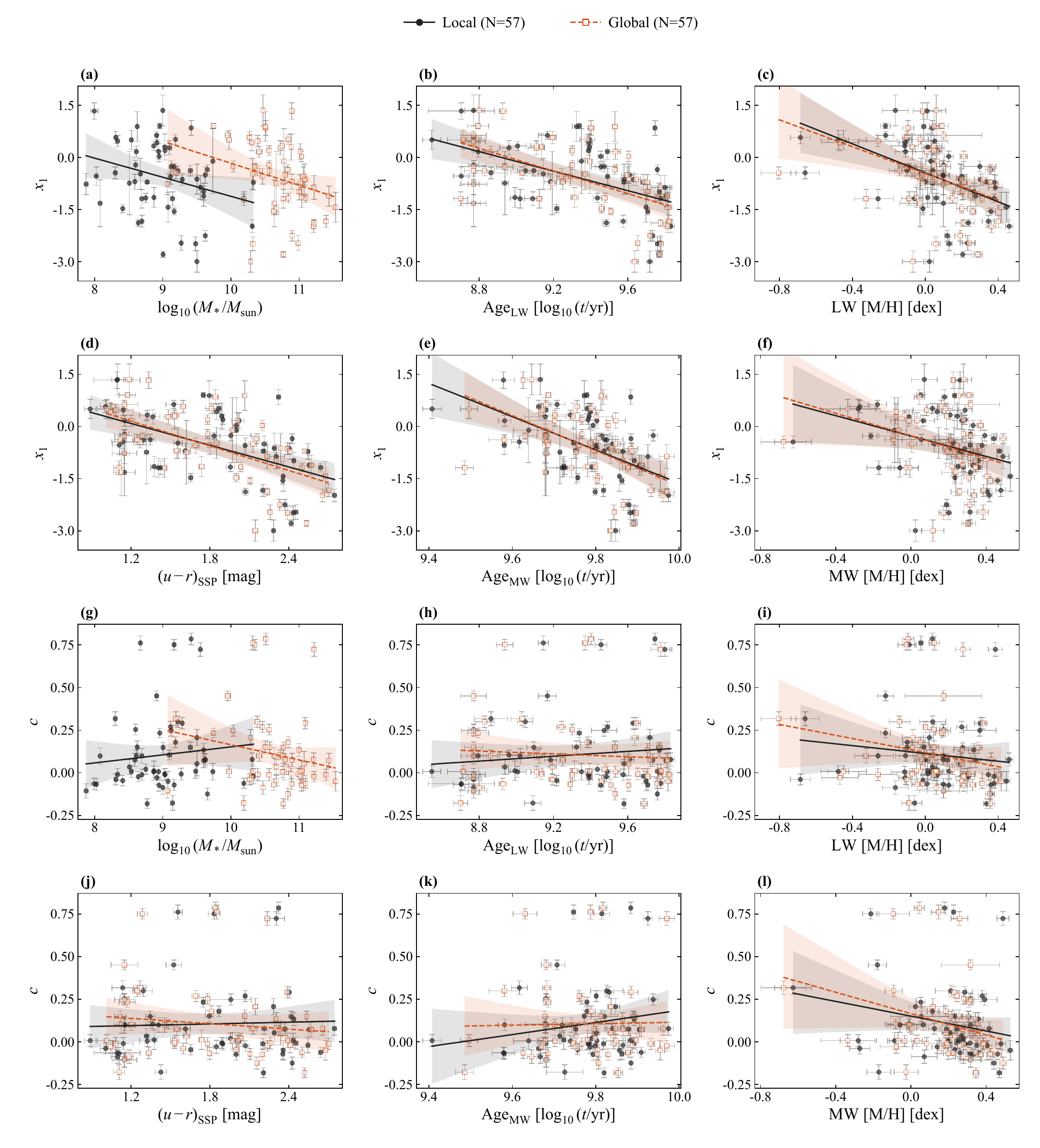}
\caption{SALT2 stretch $x_1$ [panels (a)--(f)] and SN colour $c$ [panels (g)--(l)] against six
stellar properties for 57 SNe in 55 hosts. In each six-panel block, the top row shows stellar mass, LW age and LW metallicity, while the bottom row shows SSP-modelled colour, MW age and MW metallicity. Black circles and orange open squares denote local and global measurements. Solid black and dashed orange lines show posterior medians of the LinMix mean relations for the local and global predictors, respectively. Shaded bands give pointwise 95\% credible intervals for the fitted means. Capped error bars show the saved ten-refit stellar bootstrap uncertainties horizontally and the F99 SALT2 uncertainties vertically.}
\label{fig:stellar-properties-lightcurves}
\end{figure*}

Figure~\ref{fig:stellar-properties-lightcurves} shows that $x_1$ decreases with stellar age, colour, mass and metallicity in both the local and global apertures. Thus, SNe~Ia with broad, slow-declining light curves (high $x_1$) tend to occur in young, blue, low-mass, and metal-poor environments, whereas those with narrow light curves are found mainly in old, red, massive, and metal-rich environments. This agrees with earlier studies showing that SNe~Ia with broad, slow-declining light curves occur mainly in blue, star-forming galaxies \citep[e.g.,][]{Hamuy1996,Branch1996,Hamuy2000,Sullivan2006,Lampeitl2010,Ginolin2025b}. However, our analysis cannot determine which property drives the relation with $x_1$, because stellar mass, age, colour, and metallicity are mutually correlated.

The relations with the SN colour parameter $c$ are weak for all six properties in both apertures. The observed SN colour reflects both intrinsic colour variations and reddening by host-galaxy dust \citep{Brout2021}. The dust column along the SN line of sight can vary even between regions with similar mean stellar properties. Our aperture measurements do not directly measure either the dust along the SN line of sight or the intrinsic SN colour. This may explain why the environmental relations are clearer for $x_1$ than for $c$ in this sample.

For each stellar property and aperture, we also split the sample into two equal-sized groups with low and high property values and compare their $x_1$ and $c$ distributions using KS tests. The $x_1$ distributions differ significantly ($p_{\rm KS}\lesssim0.01$) in all comparisons except local stellar mass, whereas the $c$ distributions show no clear separation, supporting the weak colour trends seen in Figure~\ref{fig:stellar-properties-lightcurves}.

Overall, light-curve stretch shows similar trends with both local and global stellar properties, as expected from the strong correlations between local and global host-galaxy properties found in Section~\ref{subsubsec:localglobal-correlations}. In Section~\ref{subsec:step-results}, we test whether local and global stellar ages yield different environmental steps in standardised SN~Ia luminosity.

\subsection{Local and Global Age Steps and the Mass Step}\label{subsec:step-results}

As discussed in the Introduction, the mass step has become an important correction in SN~Ia luminosity standardisation \citep{Kelly2010,Sullivan2010}. However, its physical origin remains unclear. Several studies have linked the mass step to stellar age \mbox{\citep{Rose2019,Rigault2020}}, environmental colour \mbox{\citep{Roman2018}}, and dust \mbox{\citep{Brout2021}}. It is therefore important to examine whether local and global measurements give different luminosity steps, since the choice of aperture may affect how these environmental dependencies are used to explain the mass step. Here we test for luminosity steps using local and global stellar ages, compare their amplitudes, and examine how including each age correction changes the mass step.

\subsubsection{Age- and Mass-step Fits}\label{subsubsec:age-mass-fits}

We use the step models described in Section~\ref{subsec:steps} to quantify how standardised SN~Ia luminosity depends on local and global stellar ages and host stellar mass. All fits use the same 57 SNe and include the stretch and colour corrections. We compare an age-only model, a mass-only model and a joint age--mass model. The mass correction always uses the global host stellar mass. The local and global comparisons refer to the age measurements. Table~\ref{tab:age-steps} gives the results for both LW and MW ages.

We first consider the age-only fits, which include the age step as the sole environmental correction. The positive age steps mean that SNe in young environments remain fainter than those in old environments after correcting for stretch and colour. Thus, age is associated with luminosity differences that remain after SN Ia standardisation. For both LW and MW age, the local-age fits give larger age-step estimates and smaller Hubble-residual scatter than the global-age fits. A SN in a locally young region can be classified as globally old if old stars dominate the rest of the galaxy, because global spectra average over the entire host. Events from locally young and locally old environments are therefore mixed together when SNe are classified by global age, which dilutes the luminosity difference between these local environments and yields a smaller age step than classification by local age.

The mass-only fit includes the host-mass step as the sole environmental correction. Its positive step means that SNe in the low-mass group are fainter than those in the high-mass group after stretch and colour correction. The relatively high mass threshold reflects the small number of low-mass hosts in our sample. This sample-selection effect was discussed by \citet{Zhang2026}. The mass-only fit provides the reference mass step against which we compare the joint models.

We next fit the age and mass steps simultaneously in the joint models, keeping the same age and mass thresholds as in the corresponding single-step fits (Table~\ref{tab:age-steps}).

With local age, the joint LW and MW age steps have significances of $2.3\sigma$ and $3.0\sigma$, respectively. The corresponding mass-step significances fall from $2.5\sigma$ in the mass-only fit to $1.5\sigma$ and $1.4\sigma$, respectively. The observed mass step may therefore partly arise from age differences among SN~Ia progenitor populations \citep[e.g.,][]{Rigault2020,Zhang2026}, as the local age step persists while the mass step weakens in the joint fits.

In the joint fits, global ages yield smaller age steps, larger Hubble-residual scatter, and smaller reductions in the mass step than local ages. Thus, local age distinguishes the standardised luminosities of SNe~Ia in young and old environments more clearly than global age, and how much of the mass step is attributed to stellar age depends on whether local or global age is used. In Section~\ref{subsubsec:age-mass-overlap}, we quantify how the joint age step and the differing fractions of young environments in the low- and high-mass host groups together determine this mass-step reduction.

\begin{table*}[!tp]
\centering
\caption{Age- and mass-step fits for the common 57-SN F99-corrected, primary 2M++ sample, comparing local and global light-weighted (LW) and mass-weighted (MW) ages. We retain stellar fits that reach the adopted maximum regularisation and apply no continuum S/N cut.\label{tab:age-steps}\label{tab:age-steps-lw-mw-layout}\label{tab:age-step-group-counts}}
\begingroup
\small
\setlength{\tabcolsep}{3.5pt}
\renewcommand{\arraystretch}{1.20}
\begin{tabular*}{\textwidth}{@{\extracolsep{\fill}}llrrrrrrr@{}}
\hline\hline
Model & Aperture & $A_{\rm thr}$ & Young/Old & Low/High & wRMS & $\sigma_{\rm int}$ & $\Delta_M$ & $\Delta_A$ \\
\hline
\multicolumn{9}{l}{\emph{Common reference models}} \\
Baseline & --- & --- & --- & --- & $0.1622$ & $0.1322\pm0.0186$ & --- & --- \\
Mass only & --- & --- & --- & $33/24$ & $0.1536$ & $0.1227\pm0.0180$ & $0.1093\pm0.0434$ & --- \\
\hline
\multicolumn{9}{l}{\emph{Light-weighted age (LW)}} \\
Age only & Local & $9.175339$ & $21/36$ & --- & $0.1500$ & $0.1151\pm0.0181$ & --- & $0.1382\pm0.0449$ \\
Age only & Global & $9.375862$ & $29/28$ & --- & $0.1547$ & $0.1222\pm0.0183$ & --- & $0.1105\pm0.0482$ \\
Age + mass & Local & $9.175339$ & $21/36$ & $33/24$ & $0.1471$ & $0.1125\pm0.0179$ & $0.0675\pm0.0453$ & $0.1095\pm0.0482$ \\
Age + mass & Global & $9.375862$ & $29/28$ & $33/24$ & $0.1513$ & $0.1192\pm0.0180$ & $0.0789\pm0.0492$ & $0.0676\pm0.0540$ \\
\hline
\multicolumn{9}{l}{\emph{Mass-weighted age (MW)}} \\
Age only & Local & $9.749373$ & $20/37$ & --- & $0.1451$ & $0.1074\pm0.0181$ & --- & $0.1677\pm0.0449$ \\
Age only & Global & $9.788116$ & $28/29$ & --- & $0.1523$ & $0.1197\pm0.0181$ & --- & $0.1241\pm0.0468$ \\
Age + mass & Local & $9.749373$ & $20/37$ & $33/24$ & $0.1426$ & $0.1049\pm0.0179$ & $0.0612\pm0.0430$ & $0.1441\pm0.0473$ \\
Age + mass & Global & $9.788116$ & $28/29$ & $33/24$ & $0.1500$ & $0.1175\pm0.0179$ & $0.0678\pm0.0498$ & $0.0859\pm0.0538$ \\
\hline
\end{tabular*}
\endgroup
\par\smallskip
{\raggedright\small\textsc{Note}---All models use the same 57 SNe. Young/Old and Low/High give the age- and mass-group counts, respectively. Both partitions in each joint fit refer to the same 57 SNe. A dash indicates that the corresponding partition is not used in that model. The common mass threshold is $M_{\rm thr}=10.786726$ in IFU-integrated $\log_{10}(M_*/M_\odot)$. This threshold differs from the conventional cut of 10. Age thresholds are in LW or current-mass-weighted mean $\log_{10}(t/\mathrm{yr})$. Each age threshold is identical between its age-only and joint fits. Thresholds were selected from the single-step profile likelihoods with at least 15 SNe per side and then fixed. Steps, intrinsic scatter and wRMS are given in mag. The reported errors are calculated from the likelihood curvature after the thresholds have been fixed. Positive steps mean low minus high mass and young minus old age. All wRMS values use the same no-step Baseline inverse-variance weights.\par}
\end{table*}

\subsubsection{Age--Mass Mixing and the Mass-step Reduction}\label{subsubsec:age-mass-overlap}

Adding an age step reduces the fitted mass step because young environments are more common in low-mass hosts than in high-mass hosts. Since SNe~Ia in young environments remain fainter than those in old environments after light-curve standardisation, part of this age-related luminosity offset is absorbed into the mass step when age is omitted from the model. The size of this reduction depends on two factors: the luminosity difference between young and old environments in the joint fit ($\Delta_A^{\rm joint}$), and the difference in the young-population fraction between the low-mass ($\mathcal{L}$) and high-mass ($\mathcal{H}$) host groups.

We quantify the difference in the young fractions between the low- and high-mass groups as
\begin{equation}
 D_A^{(w)}=\frac{\sum_{i\in\mathcal L}w_iS_{A,i}}{\sum_{i\in\mathcal L}w_i}
 -\frac{\sum_{i\in\mathcal H}w_iS_{A,i}}{\sum_{i\in\mathcal H}w_i},
 \label{eq:age-mass-mixing}
\end{equation}
where $S_{A,i}=1$ denotes a young environment and $w_i=1/V_i$ uses the residual variance from the corresponding joint fit (Equation~\ref{eq:step-variance}). Defining the mass-step reduction as $R_M=\Delta_M^{\rm mass}-\Delta_M^{\rm joint}$, where $\Delta_M^{\rm mass}$ and $\Delta_M^{\rm joint}$ are the mass steps from the mass-only and joint age--mass fits, respectively, we decompose it as
\begin{equation}
 R_M=\Delta_A^{\rm joint}D_A^{(w)}+\delta_{\rm refit}.
 \label{eq:mass-reduction-prediction}
\end{equation}
Here, $\Delta_A^{\rm joint}D_A^{(w)}$ is the exact reduction caused by adding the age term when the standardisation parameters ($\alpha$, $\beta$, and $\sigma_{\rm int}$) are held fixed at their joint-fit values. The residual term $\delta_{\rm refit}$ accounts for the minor additional shift introduced when $\alpha$, $\beta$, and $\sigma_{\rm int}$ are refitted in the mass-only model.

Table~\ref{tab:age-mass-mixing} lists these quantities for all four age definitions. In every case, $\delta_{\rm refit}$ is small, confirming that the mass-step reduction is dominated by the product $\Delta_A^{\rm joint}D_A^{(w)}$. In our sample, global ages yield larger $D_A^{(w)}$ values than local ages, reflecting the strong overlap between global host age and global host mass. However, local ages yield larger joint age steps ($\Delta_A^{\rm joint}$) than global ages do. As a result, both $\Delta_A^{\rm joint}D_A^{(w)}$ and the total reduction $R_M$ are larger with local age than with global age, for both LW and MW ages. Thus, compared with global age, the larger mass-step reduction with local age is driven primarily by a clearer luminosity difference between young and old environments rather than by a stronger overlap with global host mass.

\begin{table*}[!tp]

\caption{Reduction in the fitted mass step after age is included in the model for the 57-SN sample.\label{tab:age-mass-mixing}}
\small
\renewcommand{\arraystretch}{1.15}
\begin{tabular*}{\textwidth}{@{\extracolsep{\fill}}lrrrrr@{}}
\hline\hline
Age & $D_A^{(w)}$ & $\Delta_A^{\rm joint}$ & $\Delta_A^{\rm joint}D_A^{(w)}$ & $R_M$ & $\delta_{\rm refit}$ \\
\hline
Local LW & 0.4180 & $0.1095\pm0.0482$ & 0.0458 & 0.0418 & -0.0039 \\
Local MW & 0.3623 & $0.1441\pm0.0473$ & 0.0522 & 0.0481 & -0.0041 \\
Global LW & 0.5403 & $0.0676\pm0.0540$ & 0.0365 & 0.0303 & -0.0062 \\
Global MW & 0.5647 & $0.0859\pm0.0538$ & 0.0485 & 0.0415 & -0.0070 \\
\hline
\end{tabular*}
\par\smallskip
{\raggedright\small\textsc{Note}---$D_A^{(w)}$ is the difference in weighted young fractions and is dimensionless. All other quantities are in magnitudes. $\Delta_A^{\rm joint}$ errors are computed from the likelihood curvature at fixed thresholds. $R_M$ is the mass-only step minus the joint mass step; a positive value means that the fitted mass step decreases after age is added. $\delta_{\rm refit}$ is the remaining change caused by refitting $\alpha$, $\beta$ and $\sigma_{\rm int}$.}
\end{table*}

\subsection{Local and Global Gas-phase Oxygen Abundances}\label{subsec:gas-metallicity}

We derive gas-phase oxygen abundances from the DR17 MaNGA DAP emission-line maps \citep{Belfiore2019}, using the same local 1~kpc-radius and global apertures. The abundance calibrations used below are based on H\,II regions \citep{Marino2013}.

We reject spaxels flagged as unreliable by the DAP masks and require $S/N\geq3$ in H$\alpha$, H$\beta$, [O\,III]$\lambda5007$ and [N\,II]$\lambda6584$. We then classify the remaining spaxels using the Baldwin-Phillips-Terlevich (BPT; \citealt{Baldwin1981}) diagram, which compares $\log_{10}([\mathrm{O\,III}]/\mathrm{H}\beta)$ with $\log_{10}([\mathrm{N\,II}]/\mathrm{H}\alpha)$. We retain spaxels in the star-forming region below the curve defined by \citet{Kauffmann2003}. We also require an H$\alpha$ equivalent width of at least 6~\AA\ to further reduce contamination from gas ionised by evolved stars \citep[e.g.,][]{MoralesVargas2020}.

We replace the DAP Milky Way extinction correction \citep{ODonnell1994} with F99 \citep{Fitzpatrick1999}. For the selected spaxels, we correct for dust within the host using the H$\alpha$/H$\beta$ ratio and F99 with $R_V=3.1$. We assume an intrinsic H$\alpha$/H$\beta$ ratio of 2.86 \citep{Hummer1987}. For spaxels with an observed ratio below this value, we apply no internal dust correction. After correcting the emission-line fluxes for internal dust, we sum them within the local and global apertures and use the summed fluxes to derive the oxygen abundance in each aperture.

We use the \citet{Marino2013} strong-line calibrations for $Z\equiv12+\log_{10}({\rm O/H})$:
\begin{align}
 Z_{\rm O3N2}&=8.533-0.214\,\mathrm{O3N2},\\
 Z_{\rm N2}&=8.743+0.462\,\mathrm{N2},
\end{align}
where $\mathrm{O3N2}=\log_{10}\{([\mathrm{O\,III}]/\mathrm{H}\beta)/([\mathrm{N\,II}]/\mathrm{H}\alpha)\}$ and $\mathrm{N2}=\log_{10}([\mathrm{N\,II}]/\mathrm{H}\alpha)$. We restrict each diagnostic to its calibrated range, $-1.1\leq\mathrm{O3N2}\leq1.7$ and $-1.6\leq\mathrm{N2}\leq-0.2$.

We generate 2000 Monte Carlo realisations of the emission-line fluxes, incorporating the available MaNGA spatial covariance and local--global aperture overlap, to propagate uncertainties through the Balmer decrement correction without reclassifying spaxels. We retain an aperture only if all four lines remain positive in at least 98\% of the realisations. The resulting statistical errors do not include systematic uncertainties from spaxel classification, PSF effects, inter-line correlations, or the abundance calibrations.

\begin{figure}[!htbp]
\centering
\includegraphics[width=\columnwidth]{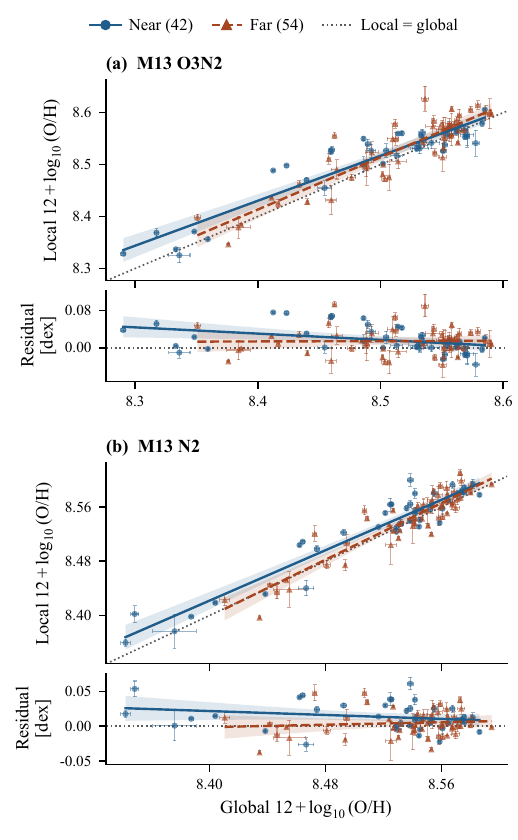}
\caption{Local and global gas-phase oxygen abundances for 96 SN positions in 95 hosts. Panels (a) and (b) show the O3N2 and N2 results, respectively. Blue circles and orange triangles show the near and far groups, split at $d_{\rm DLR}=0.659$. Lines show the LinMix fits, and shaded bands show pointwise 95\% credible intervals for the fitted means. The bottom part of each panel shows $Z_{\rm local}-Z_{\rm global}$. Error bars show $1\sigma$ statistical uncertainties. The errors on these differences include the available local--global covariance.}
\label{fig:gas-metallicity}
\end{figure}

Both diagnostics yield 96 local--global pairs in 95 hosts from the 242-position DAP catalogue. We use the same distance threshold as in Section~\ref{subsubsec:localglobal-correlations}, $d_{\rm DLR}=0.659$, giving 42 near and 54 far positions. Figure~\ref{fig:gas-metallicity} shows the separate LinMix fits for these groups.

Both the near and far groups exhibit tight local--global correlations in gas-phase oxygen abundance. Near the median global abundance, their fitted local abundances are similar, and the slope difference is consistent with zero within the statistical uncertainties, indicating no clear difference between the near and far relations. Although gas-phase oxygen abundance traces the present interstellar gas in star-forming regions whereas mean stellar metallicity reflects stars formed over the galaxy's history, both stellar metallicity and gas-phase oxygen abundance yield consistent results, showing a strong and significant correlation between local and global apertures.

\subsection{Local--global Correlations in Two Host-redshift Bins}\label{subsec:redshift-robustness}

\begin{figure}[htbp!]
\centering
\includegraphics[width=\columnwidth]{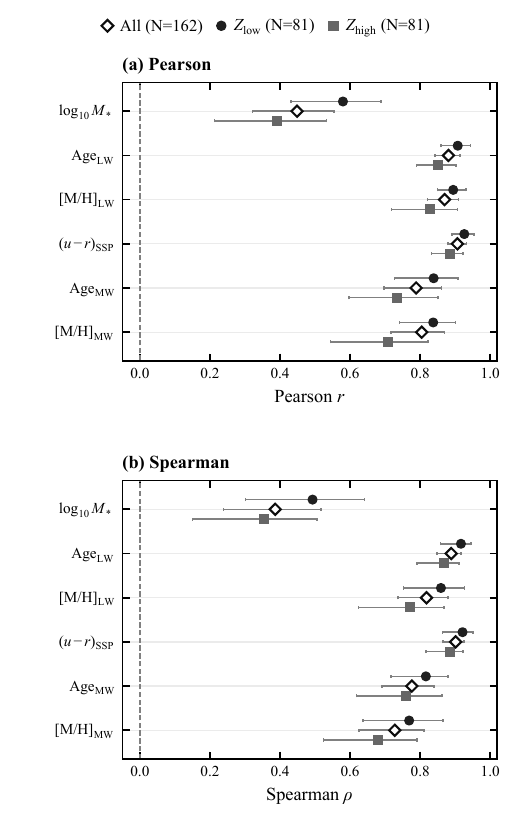}
\caption{Local--global Pearson $r$ (top panel) and Spearman $\rho$ (bottom panel) for the 162-position stellar sample. Diamonds show the full sample. Filled circles and squares show the two bins divided at the median catalogue host redshift $z=0.0336$, with 81 positions per bin. Grey bars give 95\% percentile intervals from 2000 host-level bootstrap samples. Each resampled host contributes all of its SN positions in the corresponding sample.}
\label{fig:redshift-robustness}
\end{figure}

To test the robustness of our results across the sample redshift range, we split the 162-position sample at the median host redshift ($z=0.0336$) into equal-sized low-redshift ($Z_{\rm low}$) and high-redshift ($Z_{\rm high}$) subsamples. Figure~\ref{fig:redshift-robustness} shows their local--global properties correlations. Both subsamples recover the strong correlations between local and global apertures in colour, stellar age, and metallicity, together with the weak correlation in stellar mass.

Across all six properties, both the Pearson and Spearman coefficients are slightly lower in $Z_{\rm high}$ than in $Z_{\rm low}$, although the $Z_{\rm low}$ and $Z_{\rm high}$ coefficients remain consistent within their 95\% bootstrap confidence intervals. No significant redshift evolution is expected between the low- and high-redshift subsamples, because the entire sample is confined to low redshifts ($z \lesssim 0.1$). While the modest, uniform decline in $Z_{\rm high}$ could involve redshift-dependent observational or selection factors---such as physical resolution, host-mass composition, or spectral signal-to-noise ratio---its exact origin remains unclear and cannot be determined from the present data.

\section{Discussion}\label{sec:discussion}

Correlations between SN~Ia standardised luminosities and host-galaxy properties motivate environmental corrections, but they do not establish whether global host measurements adequately represent the SN explosion site. \citet{Kelsey2026} tested this issue through UV-to-FIR SED fitting of 90 nearby SN environments. Here, we extend the comparison to optical full-spectrum fitting of 162 SN positions and connect it to standardisation tests for 57 SNe. This complements our earlier age-step analysis \citep{Zhang2026} by testing how the choice between local and global measurements changes the inferred environmental dependence.

A strong correlation across the sample does not imply that the local and global values of each SN are equal. The median colour and age differences are close to zero, but individual SN sites can show substantial differences, and these differences change with SN position in the host. The stellar-mass difference mainly reflects the areas covered by the local and global apertures, while the metallicity difference remains sensitive to the adopted SSP models. Thus, local and global measurements can follow the same overall trend without agreeing at individual SN sites.

Our results are consistent with \citet{Kelsey2026}, who found strong correlations between local and global host-galaxy properties but also systematic differences between local and global host properties derived from UV-to-FIR SED fitting. Using full-spectrum fitting, we reach the same physical conclusion: global measurements trace broad stellar-population trends but do not reproduce the local stellar populations at individual SN sites. However, absolute ages from our analysis and \citet{Kelsey2026} should not be compared directly, as the two analyses use different age definitions, aperture sizes (1~kpc versus 3~kpc), wavelength ranges, and fitting methods.

The results of SN~Ia luminosity standardisation depend directly on whether local or global age is used, because global measurements do not fully represent the local stellar population at individual SN sites. In our sample, young environments are more common in low-mass hosts than in high-mass hosts, so a mass-only model absorbs part of the age-related luminosity offset into the mass step, causing the fitted mass step to decrease once age is included. Although global ages produce a larger difference in the young-population fraction between the low- and high-mass host groups than local ages do, local ages yield a larger joint age step, resulting in a greater overall reduction in the mass step (Table~\ref{tab:age-mass-mixing}). Local age therefore distinguishes the standardised luminosities of young and old environments more clearly than global age, suggesting that global age measurements can underestimate the role of stellar age in the mass step.

\subsection{Limitations}\label{subsec:limitations}

First, although the MaNGA data are sampled on $0.5^{\prime\prime}$ spaxels, their effective spatial resolution is set by the PSF \citep{Law2016}. The physical $r$-band PSF FWHM reaches 5.48~kpc in the stellar-property sample and has a median of 2.15~kpc in the 57-SN standardisation sample, so a 1~kpc-radius aperture still mixes light from surrounding regions. This resolution effect varies with host distance and tends to dilute real local--global differences, and its exact impact on the measured luminosity steps remains unquantified \citep{Zhang2026}.

Second, our SN~Ia standardisation analysis is limited to 57 SNe~Ia and includes few low-mass hosts. The reported step uncertainties are computed at fixed thresholds and do not include threshold-selection uncertainty, because the age and mass thresholds are selected from this sample. In addition, our stellar-property comparisons neglect the covariance between local and global spectral measurements, even though the local aperture lies within the global IFU footprint, and some spectral fits reach the maximum allowed regularisation. Larger SN~Ia samples with broader host-mass coverage than the present dataset, together with comprehensive error modelling, will be needed to test the robustness of these results.

Finally, the inferred stellar-population properties---particularly stellar metallicities---are affected by the age--metallicity degeneracy and depend on the adopted SSP templates \citep{Ge2019}. Applying the same fitting setup to both local and global spectra can cancel some common systematic offsets, but it does not eliminate this model dependence. Future work should therefore test these local--global relations, especially for stellar metallicity, with alternative SSP models.

\subsection{Prospects for Spatially Resolved Studies}

IFS studies have already demonstrated the value of spatially resolved host observations for SN~Ia studies. Previous surveys have linked local H$\alpha$ emission, specific star-formation rates, and stellar populations to SN~Ia observables using SNIFS \citep{Rigault2013,Rigault2020}, CALIFA and PISCO \citep{Galbany2014,Galbany2018}, MaNGA \citep{Zhang2021}, the Mitchell Spectrograph \citep{Isaacs2025}, and combined HST near-ultraviolet imaging with MUSE spectroscopy \citep{Galbany2026}. Our results build directly on this effort by comparing local and global stellar populations within a single full-spectrum fitting framework and showing that local stellar age captures the environmental luminosity step more clearly than global age.

Our results and the limitations above suggest two useful avenues for future work. First, combining high-resolution IFS and multiband imaging with larger, well-calibrated SN~Ia samples that include more low-mass hosts than our current sample will reduce PSF blending in distant hosts and help quantify the relative roles of local stellar age, host mass, and local dust in SN~Ia standardisation. Second, while spatially resolved spectroscopy is currently largely restricted to nearby galaxies, high-redshift cosmological surveys still rely primarily on integrated host photometry. Extending spatially resolved host observations beyond the local Universe will therefore be important for reducing environmental systematics in SN~Ia cosmology, because global properties cannot be assumed to represent the local explosion site directly.

\section{Conclusions}\label{sec:conclusions}

Using MaNGA spectra and pPXF fitting with BC03 stellar population templates, we compare stellar properties within 1~kpc-radius apertures at 162 SN Ia positions in 158 hosts with measurements integrated over each host's usable IFU footprint. For a subsample of 57 SNe Ia, we examine the correlations between light-curve parameters and local and global stellar-population properties, and compare the effects of local and global stellar ages on luminosity standardisation.

Specifically, the key findings are as follows:

\begin{enumerate}

\item \emph{Global host properties trace overall population trends but do not represent individual local SN environments.}
Local and global colours, stellar ages, and stellar metallicities are strongly correlated across the sample, yet individual SN sites often deviate substantially from their host global values. These local--global offsets vary systematically with radial position: outer SN sites tend to be younger and bluer than the host average and have lower local stellar-mass surface densities than inner sites. Global properties alone can therefore miss significant environmental differences at individual SN sites, because integrated host spectra blend light from different radii.

\item \emph{Light-curve stretch correlates with both local and global environments, whereas SN colour does not.}
In both local and global apertures, SNe~Ia with broad, slow-declining light curves (high $x_1$) occur preferentially in young, blue, low-mass, and metal-poor environments, whereas correlations with the SALT2 colour parameter $c$ are weak for all six stellar properties.

\item \emph{Compared with global age, local stellar age distinguishes standardised SN~Ia luminosities more clearly and yields a larger mass-step reduction.}
After stretch and colour standardisation, SNe~Ia in young environments remain fainter than those in old environments. For both light-weighted and mass-weighted ages, local-age fits yield larger age steps and smaller Hubble-residual scatter than global-age fits. This is likely because global ages average over the entire host and mix SNe from locally young and locally old environments, diluting the luminosity difference between these local environments. The mass step decreases when age and host mass are fitted simultaneously in the standardisation, and the reduction is larger with local age than with global age. These results suggest that the observed mass step may partly arise from age differences among SN~Ia progenitor populations, because young environments are more common in low-mass hosts than in high-mass hosts.

\end{enumerate}

In addition, gas-phase oxygen abundances give results consistent with mean stellar metallicities, showing strong and significant local--global correlations with no clear difference between the near and far host-centric groups. 

In summary, strong correlations between local and global host-galaxy properties do not mean that global host properties can replace local measurements around individual SN sites. This is especially relevant for high-redshift SN~Ia cosmology, where host properties are typically derived from integrated photometry rather than spatially resolved spectroscopy. Combining large, well-measured SN~Ia samples with spatially resolved host imaging and spectroscopy across a broad redshift range will therefore be key to clarifying how local environments affect SN~Ia luminosity standardisation.

\begin{acknowledgements}
This work is supported by the National Natural Science Foundation of China (NSFC Nos. 12288102, 12333008 and 12125303), the National Key R\&D Program of China (grant Nos. 2021YFA1600401, 2021YFA1600403), the Strategic Priority Research Program of the Chinese Academy of Sciences (grant Nos. XDB1160303, XDB1160000, XDB1160200, XDB1160201, XDB1160300), Yunnan Fundamental Research Projects (No. 202401BC070007), the Yunnan Revitalization Talent Support Program-Science \& Technology Champion Project (No. 202305AB350003), the New Cornerstone Science Foundation through the XPLORER PRIZE, the CAS Project for Young Scientists in Basic Research (YSBR-148) and International Centre of Supernovae (ICESUN), Yunnan Key Laboratory of Supernova Research (No. 202505AV340004), the Yunnan Revitalization Talent Support Program ``YunLing Scholar'' project, and the China Manned Space Program with grant No. CMS-CSST-2025-A13.
\end{acknowledgements}

\bibliographystyle{aa}
\bibliography{references}

\begin{appendix}
\onecolumn
\begin{landscape}
\section{Stellar property and light-curve catalogues}\label{app:catalogues}

Table~\ref{tab:stellar-catalogue} lists the first 30 of the 162 SN positions in alphabetical order. The full electronic catalogue includes all six stellar properties. Table~\ref{tab:lightcurve-catalogue} lists the SALT2-T21 parameters for the common 57-SN sample. Definitions and uncertainties are specified in the table notes.

\begingroup
\renewcommand{\arraystretch}{1.00}
\setlength{\tabcolsep}{5pt}
\setlength{\LTpre}{0pt}
\footnotesize
\begin{longtable}{lrrrrrrrr}
\caption{Local and global stellar properties: a 30-position example\label{tab:stellar-catalogue}}\\
\hline\hline
SN & \multicolumn{2}{c}{$\log_{10}(M_*/M_\odot)$ [dex]} & \multicolumn{2}{c}{$(u-r)_{\rm SSP}$ [mag]} & \multicolumn{2}{c}{$\mathrm{Age}_{\mathrm{LW}}$ [$\log_{10}(t/\mathrm{yr})$]} & \multicolumn{2}{c}{$\mathrm{Age}_{\mathrm{MW}}$ [$\log_{10}(t/\mathrm{yr})$]} \\
 & Local & Global & Local & Global & Local & Global & Local & Global \\
\hline
\endfirsthead
\multicolumn{9}{c}{\tablename~\thetable{} continued from previous page}\\
\hline\hline
SN & \multicolumn{2}{c}{$\log_{10}(M_*/M_\odot)$ [dex]} & \multicolumn{2}{c}{$(u-r)_{\rm SSP}$ [mag]} & \multicolumn{2}{c}{$\mathrm{Age}_{\mathrm{LW}}$ [$\log_{10}(t/\mathrm{yr})$]} & \multicolumn{2}{c}{$\mathrm{Age}_{\mathrm{MW}}$ [$\log_{10}(t/\mathrm{yr})$]} \\
 & Local & Global & Local & Global & Local & Global & Local & Global \\
\hline
\endhead
\hline
\endfoot
\hline\hline
\endlastfoot
2005hn & $8.527\pm0.011$ & $9.906\pm0.021$ & $1.020\pm0.016$ & $1.005\pm0.048$ & $8.703\pm0.020$ & $8.703\pm0.046$ & $9.5696\pm0.0019$ & $9.5675\pm0.0050$ \\
2006ha & $9.366\pm0.045$ & $10.503\pm0.080$ & $0.965\pm0.031$ & $1.027\pm0.040$ & $8.744\pm0.072$ & $8.709\pm0.075$ & $9.833\pm0.062$ & $9.728\pm0.118$ \\
2007px & $8.6118\pm0.0093$ & $10.362\pm0.015$ & $1.110\pm0.040$ & $1.109\pm0.044$ & $8.703\pm0.035$ & $8.703\pm0.041$ & $9.5806\pm0.0038$ & $9.5806\pm0.0043$ \\
2007qd & $7.459\pm0.036$ & $9.9994\pm0.0096$ & $1.149\pm0.066$ & $1.118\pm0.017$ & $8.770\pm0.053$ & $8.7696\pm0.0090$ & $9.6809\pm0.0065$ & $9.6779\pm0.0015$ \\
2007sw & $9.254\pm0.053$ & $10.186\pm0.039$ & $1.490\pm0.036$ & $1.318\pm0.035$ & $9.110\pm0.051$ & $8.923\pm0.040$ & $9.756\pm0.067$ & $9.617\pm0.073$ \\
2010ag & $8.4391\pm0.0082$ & $10.5841\pm0.0044$ & $1.459\pm0.030$ & $1.996\pm0.010$ & $9.068\pm0.029$ & $9.470\pm0.011$ & $9.7355\pm0.0053$ & $9.7988\pm0.0029$ \\
2013gq & $9.430\pm0.010$ & $10.853\pm0.014$ & $2.259\pm0.016$ & $2.294\pm0.012$ & $9.668\pm0.018$ & $9.734\pm0.029$ & $9.882\pm0.012$ & $9.931\pm0.021$ \\
2017ejw & $8.006\pm0.031$ & $9.486\pm0.017$ & $1.001\pm0.103$ & $1.238\pm0.034$ & $8.770\pm0.107$ & $8.931\pm0.039$ & $9.6624\pm0.0097$ & $9.575\pm0.019$ \\
2018amo & $8.7714\pm0.0056$ & $10.7720\pm0.0089$ & $2.207\pm0.012$ & $2.5210\pm0.0090$ & $9.5793\pm0.0092$ & $9.688\pm0.018$ & $9.8200\pm0.0023$ & $9.854\pm0.010$ \\
2018bbz & $9.0048\pm0.0088$ & $10.772\pm0.011$ & $2.419\pm0.016$ & $2.5353\pm0.0085$ & $9.7687\pm0.0067$ & $9.771\pm0.016$ & $9.8909\pm0.0032$ & $9.8912\pm0.0087$ \\
2018ccl & $8.9073\pm0.0047$ & $10.7438\pm0.0087$ & $2.1523\pm0.0094$ & $2.226\pm0.023$ & $9.5441\pm0.0073$ & $9.607\pm0.017$ & $9.8119\pm0.0018$ & $9.895\pm0.012$ \\
2018dem & $8.8698\pm0.0083$ & $11.0407\pm0.0051$ & $1.375\pm0.025$ & $1.736\pm0.022$ & $8.992\pm0.024$ & $9.314\pm0.020$ & $9.7235\pm0.0045$ & $9.7804\pm0.0037$ \\
2018fbh & $9.097\pm0.033$ & $10.724\pm0.027$ & $1.365\pm0.055$ & $1.482\pm0.033$ & $8.960\pm0.050$ & $9.107\pm0.044$ & $9.679\pm0.049$ & $9.801\pm0.039$ \\
2018ggt & $9.0772\pm0.0052$ & $11.5370\pm0.0071$ & $2.3582\pm0.0078$ & $2.680\pm0.014$ & $9.6985\pm0.0071$ & $9.817\pm0.020$ & $9.8569\pm0.0025$ & $9.955\pm0.011$ \\
2018gvb & $9.735\pm0.018$ & $10.7779\pm0.0085$ & $2.0024\pm0.0081$ & $1.9717\pm0.0077$ & $9.351\pm0.020$ & $9.395\pm0.013$ & $9.639\pm0.036$ & $9.679\pm0.019$ \\
2018gxq & $7.875\pm0.027$ & $9.069\pm0.013$ & $1.149\pm0.094$ & $1.149\pm0.037$ & $8.770\pm0.073$ & $8.770\pm0.030$ & $9.6809\pm0.0075$ & $9.6809\pm0.0033$ \\
2018lyg & $9.693\pm0.017$ & $10.808\pm0.021$ & $1.664\pm0.041$ & $1.457\pm0.030$ & $9.361\pm0.035$ & $9.075\pm0.041$ & $9.862\pm0.017$ & $9.689\pm0.026$ \\
2018mbr & $9.6636\pm0.0065$ & $10.3548\pm0.0037$ & $2.403\pm0.011$ & $2.3188\pm0.0079$ & $9.746\pm0.010$ & $9.735\pm0.012$ & $9.8877\pm0.0074$ & $9.8635\pm0.0071$ \\
2019aaoz & $9.8386\pm0.0100$ & $10.8195\pm0.0068$ & $2.470\pm0.016$ & $2.4534\pm0.0077$ & $9.747\pm0.021$ & $9.737\pm0.012$ & $9.884\pm0.012$ & $9.8776\pm0.0072$ \\
2019abk & $8.537\pm0.012$ & $9.9787\pm0.0066$ & $1.978\pm0.037$ & $2.055\pm0.017$ & $9.430\pm0.027$ & $9.467\pm0.016$ & $9.7883\pm0.0049$ & $9.7937\pm0.0037$ \\
2019bkh & $8.641\pm0.028$ & $9.5986\pm0.0094$ & $1.206\pm0.063$ & $1.341\pm0.029$ & $8.882\pm0.056$ & $9.107\pm0.027$ & $9.834\pm0.025$ & $9.7343\pm0.0052$ \\
2019lyb & $8.8675\pm0.0073$ & $10.754\pm0.023$ & $1.323\pm0.058$ & $1.532\pm0.032$ & $9.006\pm0.047$ & $9.109\pm0.032$ & $9.7395\pm0.0063$ & $9.702\pm0.039$ \\
2019pfe & $9.286\pm0.013$ & $11.091\pm0.011$ & $2.404\pm0.013$ & $2.3890\pm0.0073$ & $9.629\pm0.016$ & $9.645\pm0.023$ & $9.833\pm0.011$ & $9.885\pm0.016$ \\
2019pig & $8.5887\pm0.0085$ & $10.479\pm0.030$ & $1.594\pm0.028$ & $1.811\pm0.022$ & $9.172\pm0.021$ & $9.320\pm0.044$ & $9.7503\pm0.0031$ & $9.786\pm0.054$ \\
2019tyg & $8.692\pm0.022$ & $10.7686\pm0.0060$ & $1.408\pm0.060$ & $1.4549\pm0.0099$ & $9.020\pm0.055$ & $9.123\pm0.014$ & $9.720\pm0.013$ & $9.7421\pm0.0023$ \\
2019vjm & $8.9051\pm0.0093$ & $10.535\pm0.027$ & $1.801\pm0.027$ & $1.897\pm0.029$ & $9.322\pm0.016$ & $9.384\pm0.050$ & $9.7716\pm0.0022$ & $9.834\pm0.026$ \\
2020abip & $8.6015\pm0.0074$ & $10.5614\pm0.0038$ & $1.149\pm0.034$ & $1.782\pm0.014$ & $8.770\pm0.028$ & $9.301\pm0.012$ & $9.6809\pm0.0025$ & $9.7666\pm0.0021$ \\
2020euz & $8.303\pm0.022$ & $9.1924\pm0.0099$ & $1.136\pm0.083$ & $1.269\pm0.049$ & $8.863\pm0.090$ & $9.030\pm0.060$ & $9.617\pm0.019$ & $9.6827\pm0.0096$ \\
2020ilb & $9.1873\pm0.0052$ & $10.841\pm0.016$ & $1.869\pm0.015$ & $1.812\pm0.048$ & $9.391\pm0.014$ & $9.382\pm0.039$ & $9.7798\pm0.0031$ & $9.789\pm0.011$ \\
2020zsp & $9.1140\pm0.0034$ & $11.010\pm0.012$ & $2.4775\pm0.0045$ & $2.572\pm0.014$ & $9.7861\pm0.0035$ & $9.792\pm0.025$ & $9.8971\pm0.0024$ & $9.924\pm0.014$ \\
\end{longtable}
\par\smallskip{\footnotesize\textit{Notes.} The catalogue contains 162 SN positions in 158 hosts, with shared global measurements for repeated hosts. See Section~\ref{subsec:ppxf} for the property definitions and bootstrap errors. The electronic catalogue includes LW and MW metallicities and unrounded values.\par}
\renewcommand{\arraystretch}{0.90}
\setlength{\tabcolsep}{5pt}
\small
\begin{longtable}{llrrrrrrr}
\caption{Light-curve parameters for the 57-SN standardisation sample\label{tab:lightcurve-catalogue}}\\
\hline\hline
SN & MaNGA plate--IFU & $z_{\mathrm{hel}}$ & $z_{\mathrm{cor}}$ & $t_0$ [MJD] & $m_B$ [mag] & $10^3x_0$ & $x_1$ & $c$ \\
\hline
\endfirsthead
\multicolumn{9}{c}{\tablename~\thetable{} continued from previous page}\\
\hline\hline
SN & MaNGA plate--IFU & $z_{\mathrm{hel}}$ & $z_{\mathrm{cor}}$ & $t_0$ [MJD] & $m_B$ [mag] & $10^3x_0$ & $x_1$ & $c$ \\
\hline
\endhead
\hline
\endfoot
\hline\hline
\endlastfoot
2018amo & 11830-6103 & 0.02971 & 0.03057 & $58213.235\pm0.053$ & $16.0978$ & $5.77726\pm0.18173$ & $-0.708\pm0.045$ & $-0.181\pm0.029$ \\
2018bbz & 8611-6101 & 0.02783 & 0.02756 & $58228.284\pm0.094$ & $17.2900$ & $1.92689\pm0.06624$ & $-2.788\pm0.086$ & $0.148\pm0.032$ \\
2018btb & 8945-9102 & 0.03384 & 0.03543 & $58266.521\pm0.100$ & $16.7110$ & $3.28453\pm0.11561$ & $-1.472\pm0.121$ & $-0.046\pm0.031$ \\
2018ddh & 8262-6104 & 0.03834 & 0.03985 & $58313.008\pm0.232$ & $16.9579$ & $2.61634\pm0.24212$ & $-0.625\pm0.430$ & $0.053\pm0.072$ \\
2018dem & 7965-6103 & 0.06010 & 0.05911 & $58305.477\pm0.317$ & $18.0552$ & $0.95230\pm0.03790$ & $-1.151\pm0.288$ & $0.012\pm0.057$ \\
2018emi & 9893-9102 & 0.03823 & 0.03886 & $58343.002\pm0.117$ & $17.5092$ & $1.57463\pm0.05113$ & $0.903\pm0.075$ & $0.233\pm0.029$ \\
2018fbh & 9872-9102 & 0.04140 & 0.04316 & $58349.100\pm0.169$ & $17.3138$ & $1.88514\pm0.06043$ & $0.277\pm0.203$ & $0.105\pm0.029$ \\
2018ggt & 12073-9102 & 0.04416 & 0.04354 & $58386.029\pm0.316$ & $17.0469$ & $2.41043\pm0.09794$ & $-1.434\pm0.429$ & $-0.049\pm0.057$ \\
2018gvb & 11948-3703 & 0.06424 & 0.06473 & $58388.478\pm0.736$ & $18.1400$ & $0.88077\pm0.03356$ & $-0.108\pm0.932$ & $0.007\pm0.049$ \\
2018gxq & 9514-6103 & 0.02589 & 0.02501 & $58402.058\pm0.436$ & $15.6812$ & $8.47982\pm0.51684$ & $-0.768\pm0.305$ & $-0.106\pm0.042$ \\
2019dfa & 8438-12702 & 0.02544 & 0.02650 & $58597.203\pm0.200$ & $16.3499$ & $4.58050\pm0.16365$ & $0.165\pm0.157$ & $0.100\pm0.033$ \\
2019dpw & 11963-12701 & 0.04301 & 0.04420 & $58600.955\pm0.268$ & $17.7315$ & $1.28303\pm0.04750$ & $-0.260\pm0.156$ & $0.248\pm0.033$ \\
2019gvw & 11827-12702 & 0.07133 & 0.07178 & $58645.764\pm0.089$ & $18.7171$ & $0.51763\pm0.01774$ & $-2.462\pm0.211$ & $-0.007\pm0.034$ \\
2019lpd & 9030-9102 & 0.06172 & 0.06240 & $58692.907\pm0.114$ & $18.4500$ & $0.66200\pm0.02223$ & $-0.380\pm0.153$ & $0.149\pm0.032$ \\
2019lyb & 8593-12701 & 0.03692 & 0.03739 & $58702.014\pm0.134$ & $16.8308$ & $2.94137\pm0.10253$ & $0.331\pm0.133$ & $0.005\pm0.033$ \\
2019omi & 8086-9102 & 0.03579 & 0.03614 & $58730.122\pm0.096$ & $16.7429$ & $3.18943\pm0.10599$ & $-1.556\pm0.097$ & $-0.071\pm0.032$ \\
2019pfe & 8314-12702 & 0.03108 & 0.03133 & $58739.825\pm0.131$ & $17.0838$ & $2.33000\pm0.08926$ & $-0.636\pm0.166$ & $0.291\pm0.034$ \\
2019tyg & 12511-12705 & 0.04148 & 0.04271 & $58795.241\pm0.248$ & $17.5294$ & $1.54564\pm0.07695$ & $-1.188\pm0.269$ & $0.099\pm0.043$ \\
2020abip & 12621-12703 & 0.03446 & 0.03572 & $59196.793\pm0.206$ & $17.6286$ & $1.41062\pm0.05063$ & $-0.217\pm0.129$ & $0.254\pm0.032$ \\
2020euz & 12488-6104 & 0.02265 & 0.02379 & $58945.253\pm0.240$ & $16.9127$ & $2.72759\pm0.13592$ & $-0.444\pm0.171$ & $0.317\pm0.040$ \\
2020hgg & 8988-9102 & 0.06495 & 0.06556 & $58958.408\pm0.155$ & $18.1777$ & $0.85072\pm0.02727$ & $-1.167\pm0.134$ & $0.020\pm0.030$ \\
2020ilb & 11751-6101 & 0.04994 & 0.05135 & $58980.487\pm0.128$ & $17.8174$ & $1.18552\pm0.03978$ & $0.519\pm0.137$ & $0.179\pm0.032$ \\
2020jck & 7968-12701 & 0.05155 & 0.05041 & $58980.736\pm0.588$ & $17.3501$ & $1.82309\pm0.08522$ & $0.426\pm0.231$ & $-0.029\pm0.038$ \\
2021bqv & 9038-6101 & 0.03356 & 0.03432 & $59259.268\pm0.144$ & $16.7948$ & $3.04035\pm0.12454$ & $-1.981\pm0.183$ & $0.078\pm0.038$ \\
2021dcu & 9089-12703 & 0.04184 & 0.04273 & $59269.845\pm0.160$ & $17.2173$ & $2.06023\pm0.06740$ & $-1.880\pm0.102$ & $-0.023\pm0.031$ \\
2021drc & 8450-6103 & 0.04062 & 0.04286 & $59276.174\pm0.135$ & $17.8349$ & $1.16651\pm0.04254$ & $-2.251\pm0.158$ & $0.075\pm0.037$ \\
2021hdw & 8593-12704 & 0.03419 & 0.03475 & $59310.190\pm0.104$ & $18.6021$ & $0.57548\pm0.02057$ & $-0.272\pm0.093$ & $0.751\pm0.031$ \\
2021pde & 9040-12704 & 0.04977 & 0.05033 & $59383.434\pm0.121$ & $18.1947$ & $0.83750\pm0.03293$ & $-0.547\pm0.222$ & $0.269\pm0.033$ \\
2021t & 8657-9101 & 0.04541 & 0.04490 & $59226.102\pm0.246$ & $17.2816$ & $1.94182\pm0.07300$ & $0.504\pm0.275$ & $0.008\pm0.035$ \\
2021zoj & 8657-9102 & 0.08137 & 0.08015 & $59494.100\pm0.267$ & $18.4649$ & $0.65300\pm0.02530$ & $-0.538\pm0.263$ & $-0.068\pm0.035$ \\
2022czi & 10510-6104 & 0.06370 & 0.06465 & $59640.181\pm0.264$ & $18.6850$ & $0.53314\pm0.01781$ & $-1.837\pm0.176$ & $-0.011\pm0.033$ \\
2022gwx & 11019-3701 & 0.05349 & 0.05397 & $59680.611\pm0.179$ & $19.5095$ & $0.24948\pm0.00958$ & $0.847\pm0.214$ & $0.785\pm0.034$ \\
2022jcb & 10844-12705 & 0.06323 & 0.06471 & $59710.456\pm0.355$ & $18.2756$ & $0.77734\pm0.04336$ & $-1.318\pm0.675$ & $0.099\pm0.047$ \\
2022lua & 12685-6103 & 0.05938 & 0.05831 & $59746.255\pm0.121$ & $17.2653$ & $1.97114\pm0.06843$ & $-0.350\pm0.136$ & $-0.124\pm0.035$ \\
2022rlp & 9093-3703 & 0.04566 & 0.04648 & $59815.279\pm0.208$ & $18.3782$ & $0.70727\pm0.03248$ & $-2.995\pm0.306$ & $0.207\pm0.047$ \\
2022rut & 12772-3702 & 0.06373 & 0.06311 & $59820.261\pm0.233$ & $18.4480$ & $0.66320\pm0.02657$ & $-0.982\pm0.238$ & $0.134\pm0.038$ \\
2022rzz & 8617-12701 & 0.08521 & 0.08414 & $59828.104\pm0.181$ & $18.2463$ & $0.79861\pm0.02921$ & $1.333\pm0.238$ & $-0.064\pm0.033$ \\
2022swc & 8725-6102 & 0.05417 & 0.05505 & $59835.779\pm0.128$ & $17.5997$ & $1.44868\pm0.06726$ & $0.471\pm0.162$ & $-0.010\pm0.036$ \\
2022usx & 8614-3701 & 0.05822 & 0.05804 & $59845.383\pm0.140$ & $18.0278$ & $0.97662\pm0.03229$ & $-0.505\pm0.235$ & $0.078\pm0.032$ \\
2022yrt & 11754-6104 & 0.05145 & 0.05260 & $59886.900\pm0.142$ & $17.4477$ & $1.66641\pm0.06409$ & $0.169\pm0.226$ & $0.007\pm0.033$ \\
2022zwb & 8721-12702 & 0.04393 & 0.04441 & $59904.952\pm0.124$ & $18.6512$ & $0.55000\pm0.01801$ & $0.633\pm0.118$ & $0.451\pm0.029$ \\
2023cun & 8726-12704 & 0.04643 & 0.04783 & $60019.936\pm0.241$ & $17.1468$ & $2.19855\pm0.08243$ & $0.572\pm0.181$ & $-0.039\pm0.033$ \\
2023hrw & 12621-12703 & 0.03446 & 0.03572 & $60086.492\pm0.172$ & $16.4836$ & $4.04976\pm0.18730$ & $0.196\pm0.136$ & $-0.012\pm0.036$ \\
2023ifv & 9087-3703 & 0.05310 & 0.05433 & $60080.293\pm0.196$ & $17.6330$ & $1.40496\pm0.04560$ & $-1.179\pm0.123$ & $-0.062\pm0.029$ \\
2023ocm & 9089-12703 & 0.04184 & 0.04273 & $60164.116\pm0.293$ & $19.1990$ & $0.33209\pm0.01596$ & $-0.864\pm0.345$ & $0.724\pm0.040$ \\
2023wvo & 8711-3702 & 0.06622 & 0.06709 & $60260.988\pm0.289$ & $18.4863$ & $0.64022\pm0.02711$ & $-1.112\pm0.290$ & $0.072\pm0.042$ \\
2023xhc & 8726-1901 & 0.04314 & 0.04359 & $60266.641\pm0.185$ & $16.9540$ & $2.62579\pm0.11886$ & $-0.719\pm0.222$ & $-0.020\pm0.044$ \\
2024adkc & 8245-12703 & 0.03615 & 0.03830 & $60662.063\pm0.113$ & $17.5416$ & $1.52830\pm0.05779$ & $-0.384\pm0.146$ & $0.300\pm0.034$ \\
2024bcg & 9494-3704 & 0.05376 & 0.05491 & $60346.222\pm0.354$ & $17.2845$ & $1.93672\pm0.08402$ & $1.351\pm0.445$ & $-0.087\pm0.039$ \\
2024pi & 11743-12703 & 0.04762 & 0.04890 & $60328.032\pm0.227$ & $17.6291$ & $1.40999\pm0.05252$ & $-0.697\pm0.214$ & $0.075\pm0.038$ \\
2024slm & 9040-12701 & 0.03185 & 0.03155 & $60560.100\pm0.177$ & $16.5846$ & $3.68992\pm0.16045$ & $0.888\pm0.426$ & $0.151\pm0.036$ \\
2024sln & 9038-12703 & 0.07054 & 0.07095 & $60551.491\pm0.226$ & $18.2328$ & $0.80860\pm0.02811$ & $0.298\pm0.375$ & $-0.006\pm0.032$ \\
2024ykp & 8143-1902 & 0.04138 & 0.04223 & $60611.776\pm0.216$ & $17.5927$ & $1.45809\pm0.06183$ & $-2.483\pm0.195$ & $0.009\pm0.041$ \\
2025jx & 8154-9102 & 0.02759 & 0.02684 & $60697.266\pm0.212$ & $16.2653$ & $4.95142\pm0.23419$ & $-1.185\pm0.195$ & $-0.177\pm0.043$ \\
2025uuw & 9026-6101 & 0.03009 & 0.02972 & $60922.041\pm0.250$ & $18.7207$ & $0.51591\pm0.02475$ & $-0.475\pm0.446$ & $0.761\pm0.041$ \\
2026anm & 8718-12702 & 0.03893 & 0.03971 & $61072.333\pm0.426$ & $17.2270$ & $2.04207\pm0.08638$ & $-0.740\pm0.911$ & $0.034\pm0.044$ \\
2026chr & 10842-6103 & 0.05400 & 0.05484 & $61088.902\pm0.097$ & $17.4159$ & $1.71596\pm0.05892$ & $0.029\pm0.151$ & $-0.073\pm0.034$ \\
\end{longtable}
\par\smallskip{\footnotesize\textit{Notes.} Parameters are from the saved F99-corrected SALT2-T21 fits for 57 SNe in 55 hosts. $z_{\rm hel}$ is the heliocentric host redshift and $z_{\rm cor}$ includes CMB-frame and 2M++ corrections. $t_0$ is in MJD, and $m_B$ is the rest-frame Bessell-$B$ peak AB magnitude before standardisation. The accompanying electronic light-curve catalogue supplies unrounded values and the fit covariance for $(t_0,x_0,x_1,c)$. See Equation~\ref{eq:step-variance} for propagation into the step fits.\par}
\endgroup

\end{landscape}
\end{appendix}
\end{document}